\documentclass[11pt,a4paper]{article}
\usepackage[T1]{fontenc}
\usepackage[utf8]{inputenc}
\usepackage{lmodern}
\usepackage{amsmath,amssymb,mathtools,bm}
\usepackage[margin=2.4cm]{geometry}
\usepackage{microtype,enumitem}
\usepackage[colorlinks=true,linkcolor=blue!55!black,citecolor=blue!55!black,urlcolor=blue!55!black]{hyperref}
\usepackage{xcolor}
\numberwithin{equation}{section}

\title{Residual Modular Anomalies and Formal Quantum Boundary Reduction in Affine and Contact Jacobi Sigma Models}

\author{Ion V. Vancea\\[2pt]
\emph{Department of Physics,}\\
\emph{Federal Rural University of Rio de Janeiro,}\\
\emph{Cx. Postal 23851, BR 465 Km 7, 23890-000 , Serop\'edica, RJ, Brazil}\\
\href{mailto:ionvancea@ufrrj.br}{ionvancea@ufrrj.br}}
\date{December 5, 2026}

\begin{document}
\maketitle

\begin{abstract}

We study the relation between bulk gauge symmetry and boundary observables in two-dimensional Jacobi sigma models through their positive poissonizations. In the residual Batalin--Vilkovisky (BV) formulation of the associated BF theories, the anomaly is proportional to the Euler characteristic of the worldsheet and the modular character of the gauge algebra. Its presence depends on the residual boundary conditions, while its removability depends on the domain of the scalar zero-mode. For a closed worldsheet of nonzero Euler characteristic, we show that a residual counterterm on a restricted linear dual target exists precisely when the modular character is exact in Lie algebra cohomology with smooth function coefficients. In that case it solves the residual quantum master equation to all orders. Such counterterms exist on the regular components of the one-dimensional affine examples, but not near their invariant singular backgrounds. We nevertheless obtain an exact formal Batalin--Fradkin--Vilkovisky (BFV) observable reduction for subdivided intervals in these models, with commuting endpoint algebras. The outer modular automorphism of the target becomes an inner conjugation by a multiplicative holonomy function in the reduced algebra. We compare a zero-bivector Jacobi family with a nonzero linear Jacobi bivector and a contact example. The latter two exhibit higher-order corrections to the classical homogeneous Jacobi commutator in the specified orderings, even though the contact poissonization is unimodular. Thus the residual anomaly, cyclicity of the target algebra and deformation of the boundary symmetry algebra are distinct quantum effects. The constructions are finite-dimensional and formal; they do not furnish a renormalized continuum BV--BFV state or a positive Hilbert-space representation.

\end{abstract}

\section{Introduction}

The quantization of the Jacobi sigma model (JSM) raises a question that does not arise in exactly the same form for the Poisson sigma model (PSM). The Jacobi bracket is a first-order local Lie bracket rather than a derivation in each argument. Poissonization realizes it as a homogeneous sector of an ordinary Poisson bracket, but introduces an additional positive coordinate. By positive poissonization of a trivialized Jacobi pair $(\pi,R)$ on $M$ we mean the Poisson manifold $U=(0,\infty)_y\times M$ with $y=e^s$ and
\begin{equation*}
 \Pi=\partial_y\wedge R+y^{-1}\pi,\qquad Z=y\partial_y,
 \qquad \mathcal L_Z\Pi=-\Pi.
\end{equation*} It is not obvious that quantum reduction respects this sector, nor that the modular properties of the enlarged target are innocuous. Classical JSMs, their boundary theory and their algebroid formulation were studied in \cite{Bascone,Vancea,DiCosmo}. The graded-contact formulation \cite{Mehta,Contreras} provides another approach to the classical theory. Twisted Jacobi structures also arise in the gauging of sigma models with a nonclosed three-form \cite{ChatzistavrakidisSimunic2020}. In this paper, we work with the poissonized model, and we assume no quantum equivalence to the direct contact theory.

The PSM produces a deformation of the target function algebra \cite{CF2000,Kontsevich}, its classical interval reduction being the symplectic groupoid when the cotangent algebroid is integrable \cite{CFgroupoid}. The BV--BFV formalism relates bulk gauge symmetries and boundary quantization \cite{CMRclass,CMRquant,CMWglobal}.

From the field-theory perspective the PSM is a first-order constrained system. There is no worldsheet metric in its action, and the local equations remove the propagating bulk degrees of freedom on regular patches. The relevant data are instead holonomies, global zero-modes and observables at the boundary. An anomaly of the residual BRST symmetry is therefore a question about the consistency of the gauge reduction, not an anomalous divergence of a propagating matter current. On an interval, gauge transformations trivial at the ends are constraints, whereas the endpoint data remain in the reduced phase space. This makes it possible to compare two quantum tests that would be difficult to separate in a generic interacting field theory: the invariance of the bulk BV measure and the existence of a quantum algebra of endpoint observables.

The interest in sigma models based on Poisson geometry extends beyond their relation to deformation quantization. The coupling of PSMs to topological backgrounds was studied in \cite{Rosa2016}, while extensions involving supersymmetry were developed in \cite{BonezziSundellTorresGomez2015,BasileChatzistavrakidisLavau2025}. In three dimensions, the BV action of twisted $R$-Poisson sigma models was constructed in \cite{ChatzistavrakidisIkedaSimunic2022}. Poisson--Lie duality also enters the study of deformed symmetric space sigma models \cite{HoareSeibold2017}. More recently, higher-spin PSMs have been used to construct interactions in the context of holographic duality for SYK models \cite{BekaertSharapovSkvortsov2026}, and massive bigravity has been formulated as a presymplectic BV--AKSZ sigma model \cite{GrigorievGritzaenko2025}. These applications involve different geometrical and physical structures, and some go beyond two-dimensional topological field theories. They provide a broader motivation for investigating the quantum consistency of geometrically defined sigma models. Here we restrict our analysis to the poissonized JSM and to the relation between its bulk and boundary quantum structures.

However, there are distinct quantum questions: the BV master equation for bulk states, the cohomology of a boundary constraint operator and cyclicity of the target star algebra. An obstruction in one of these constructions need not imply an obstruction in the other constructions. The explicit interval model below is a test of this distinction, not a construction of an anomaly-free continuum bulk theory. In particular, the residual BV obstruction of the PSM on surfaces is already known \cite{BMZ}. The perturbative analysis on closed surfaces in \cite{BCM} also establishes the relevance of unimodularity and the topology of the source. The corresponding unimodularity problem for tensor products of commutative differential graded algebras and $L_\infty$ algebras was studied in \cite{BraunLazarev}. The cellular BF construction for unimodular Lie algebras is established \cite{Cellular}, and quantum BRST reduction can fail without suitable hypotheses \cite{BHW}. The modular symmetry of deformation quantization and traces on linear Poisson spaces have also been studied \cite{ELW,Caseiro,Dolgushev,Traces}. The affine-group examples in $\kappa$-deformation make the overlap particularly relevant \cite{Iochum,Mathieu}. 

Before specializing the residual analysis to the Jacobi models, we formulate the modular mechanism for an arbitrary finite-dimensional Lie algebra $\mathfrak g$ in the cohomology-ring BF construction. In the absolute connection complex the residual anomaly is $\Delta S_K=\chi(\Sigma)\vartheta(c)$, with $\vartheta(X)=\operatorname{tr}(\operatorname{ad}_X)$ and $c$ the constant gauge ghost. For the relative connection complex on a connected surface with nonempty boundary the constant ghost is absent and the residual anomaly vanishes. The formula for the absolute complex alone does not determine whether the anomaly is exact on an open restriction of $\mathfrak g^*$. For a closed surface with $\chi(\Sigma)\ne0$ and an open scalar dual target $V$, we prove that exactness in the residual BV complex is equivalent to the vanishing of the class of $\vartheta$ in $H^1(\mathfrak g,C^\infty(V))$, with the coefficient representation induced by the infinitesimal coadjoint action in our BRST conventions. The proof gives a scalar counterterm satisfying the residual QME exactly whenever this class vanishes. The restriction of $\vartheta$ to the stabilizer Lie algebra of a point must vanish if such a counterterm exists. These results explain the difference between the invariant singular backgrounds and the regular open domains of the affine models below. The general modular factorization is an established mechanism which is used here to formulate the counterterm problem on restricted targets and to compare it with the explicit interval reductions.

In this paper we ask how modular anomaly and affine star product structures fit together on a positive poissonization, retaining singular loci where the modular obstruction cannot be removed. We discuss two families of JSM. The first family has $\pi=0$ and a linear Jacobi vector field and its simplest representative has $\{y,x\}=x$. Although this bracket is not Abelian, its vanishing Jacobi bivector is a substantial restriction. To test which conclusions depend on that restriction, we then study the second family defined by a minimal-dimensional linear pair $\pi=u\partial_u\wedge\partial_v$, $R=u\partial_u$. Unlike the first family it has rank-two Jacobi bivector on an open dense set. The enlarged Poisson tensor can be straightened globally to an affine dual with a central coordinate, but its homogeneous structure is inequivalent to that of the one-dimensional zero-bivector affine example extended by an inert central coordinate: the coordinate straightening mixes the Jacobi base and the positive coordinate. Thus equivalence of the underlying Poisson manifolds does not imply equivalence of their homogeneous Poisson structures, or equivalence of the specified homogeneous endpoint quantizations. We prove that the modular obstruction, exact interval reduction and outer-to-inner modular lift persist, whereas the uncorrected classical Jacobi Lie representation does not persist for the transported ordering. A third example containing a contact Jacobi model shows a further separation between nonzero bivectors with symplectic poissonizations from the singular case. 

The paper is organized as follows. In Section~\ref{sec:geom}, we introduce the zero-bivector case. In Section~\ref{sec:bulk}, we formulate the residual modular mechanism for Lie algebras, analyze the absolute and relative boundary conditions and establish the counterterm criterion on restricted dual targets. In Sections~\ref{sec:star}--\ref{sec:modularlift}, we develop the homogeneous deformation and formal interval reduction of the affine family. In Section~\ref{sec:nonzero},we develop and compare nonzero examples. The final section is devoted to discussions and delineates possible extensions to general Jacobi manifolds.

The general Lie algebra analysis is restricted to the residual cohomology-ring BF model. The formal quantum BFV reduction and the quantum endpoint maps are established for the explicit models of this paper, not for arbitrary Lie algebras or general nonlinear Jacobi manifolds. 

\section{The zero-bivector family and its Poisson sigma model}\label{sec:geom}

Let $M=\mathbb R^d$, with coordinates $x=(x_1,\dots,x_d)^T$, zero Jacobi bivector and vector field $R=(C^T x)\cdot\partial_x$, where $C$ is a constant real $d\times d$ matrix, and set $\tau=\operatorname{tr}C$. The Jacobi bracket and its poissonization, in the positive coordinate $y=e^s$, are
\begin{align}
 \{f,g\}_J&=fR(g)-gR(f),& U&=(0,\infty)_y\times\mathbb R^d_x,\label{jac}\\
 \Pi&=\partial_y\wedge R,&\{F,G\}&=F_yR(G)-R(F)G_y.\label{pi}
\end{align}
Here $f,g$ are smooth functions on $M$ and $F,G$ on $U$. The derivations $D=\partial_y$ and $R$ commute, and the Schouten bracket $[D\wedge R,D\wedge R]_{\rm S}$ vanishes because it is proportional to $D\wedge R\wedge[D,R]$. The Euler vector field $Z=y\partial_y$ satisfies $\mathcal L_Z\Pi=-\Pi$. For the lift $J_f=yf$ we have
\begin{equation}
 ZJ_f=J_f,\qquad \{J_f,J_g\}=J_{\{f,g\}_J}.
 \label{eq:zero-classical-lift}
\end{equation} This is a particular instance of homogeneous Poisson geometry \cite{Mehta,Grabowski}. Note that intrinsic Jacobi modular classes should not be identified with the Poisson class without specifying the representation \cite{deLeon}.

The vector space $\mathfrak g_C=\mathbb R H\ltimes_C\mathbb R^d$ has brackets $[H,T_i]=C_{ji}T_j$, $[T_i,T_j]=0$, where $T_i$ are translation generators and repeated translation indices are summed. Its linear Poisson structure restricted to $U$ is given by the relations from equation \eqref{pi}. We denote by $B=(y,x)\in\mathfrak g_C^*$ the scalar target field and $A\in\Omega^1(\Sigma,\mathfrak g_C)$ the PSM auxiliary field on an oriented surface $\Sigma$. Then the PSM action is
\begin{equation}
 S_{\rm PSM}=\int_\Sigma \left(A_I\wedge dB^I+\tfrac12\Pi^{IJ}(B)A_I\wedge A_J\right)
 =\int_\Sigma\langle B,F_A\rangle-\int_{\partial\Sigma}\langle B,A\rangle,\quad F_A=dA+\tfrac12[A,A].\label{bf}
\end{equation}
The index $I$ runs over $H,T_i$ and $\langle\,,\,\rangle$ is the dual pairing. Thus it is a BF model on an open subset of the dual algebra. Gauge flows need only remain in $U$, while unrestricted finite coadjoint transformations need not do so. We will implement that restriction explicitly in the interval reduction.
Varying the BF form of the action gives
\begin{align}
 \delta S_{\rm BF}&=\int_\Sigma\left(\langle\delta B,F_A\rangle
 -\langle d_A^{\rm coad}B\wedge\delta A\rangle\right)
 +\int_{\partial\Sigma}\langle B,\delta A\rangle,\notag\\
 d_A^{\rm coad} B&=dB+\operatorname{ad}^*_A B,\qquad
 F_A=0,\qquad d_A^{\rm coad}B=0.
 \label{eq:bf-variation}
\end{align}
Here the coadjoint action is defined in Section~\ref{sec:bulk}. Subtraction of the boundary term in equation \eqref{bf} changes the boundary variation to $-\int_{\partial\Sigma}\langle\delta B,A\rangle$ but does not change the bulk equations. The scalar and one-form equations in the notation of equation \eqref{bf} are 
\begin{align}
dB^I+f_{IJ}{}^K B^K A_J &=0, 
\label{eq:PSM-eq-scalar}
\\
dA_I+\tfrac12 f_{JK}{}^I A_J\wedge A_K &=0.
\label{eq:PSM-eq-one-form}
\end{align}
Here the subscript on $A_I$ labels the coefficient of the basis generator $T_I$, and the superscript on $B^I=\langle B,T_I\rangle$ labels a coordinate on the dual. No index is raised or lowered by a metric.

The constrained nature of the theory is seen by taking a local worldsheet cylinder with coordinates $(t,\sigma)$, orientation $dt\wedge d\sigma$, and $A_I=A_{tI}dt+A_{\sigma I}d\sigma$. The action in equation \eqref{bf}, in its PSM form, becomes
\begin{equation}
 S_{\rm PSM}=\int dt\,d\sigma\left[-A_{\sigma I}\dot B^I+A_{tI}\mathcal G^I\right],\qquad
 \mathcal G^I=\partial_\sigma B^I+\Pi^{IJ}(B)A_{\sigma J}.
 \label{eq:hep-hamiltonian}
\end{equation}
Thus $P_I=-A_{\sigma I}$ is the momentum conjugate to $B^I$, while $A_{tI}$ imposes the Gauss constraints $\mathcal G^I=0$. With $\{B^I(\sigma),P_J(\sigma')\}=\delta^I_J\delta(\sigma-\sigma')$, the smeared constraints $\mathcal G[\epsilon]=\int d\sigma\,\epsilon_I\mathcal G^I$ close as
\begin{equation}
 \{\mathcal G[\epsilon],\mathcal G[\eta]\}=\mathcal G[[\epsilon,\eta]],
 \qquad [\epsilon,\eta]_K=f_{IJ}{}^K\epsilon_I\eta_J,
 \label{eq:hep-constraint-algebra}
\end{equation}
for smearing functions that vanish at the endpoints. Indeed, the functional derivatives with respect to $B^L$ and $P_L$ are $-\partial_\sigma\epsilon_L-\epsilon_I f_{IJ}{}^L P_J$ and $-\epsilon_I\Pi^{IL}$, respectively. Inserting them in the canonical bracket, the derivative terms combine after integration by parts to $\epsilon_I\eta_J f_{IJ}{}^K\partial_\sigma B^K$; the momentum terms give $-\epsilon_I\eta_J f_{IJ}{}^K\Pi^{KL}P_L$ by the Lie algebra Jacobi identity. This is the Hamiltonian origin of the first-class BF constraints. On the interval, the variation of $\int d\sigma\,\epsilon_I\mathcal G^I$ contains the endpoint term $[\epsilon_I\delta B^I]_{\partial I}$. The constraint generates a differentiable gauge transformation without an endpoint improvement when $\epsilon_I$ vanishes at both ends. With nonzero prescribed endpoint parameters, the term is cancelled by the variation of $-[\epsilon_I B^I]_{\partial I}$, and the endpoint values of $B$ enter the improved generator. This is the origin of the endpoint variables retained in Section~\ref{sec:reduction}. For a target of dimension $n$, the $n$ first-class constraints remove the $2n$ local canonical field components in the usual regular local count. This count does not exclude global zero-modes, boundary degrees of freedom or stabilizers on singular configurations; those are precisely the degrees of freedom that will be important below.

With the density $\rho_0=dy\,d^dx$ and the convention $X_\rho(F)=\operatorname{div}_\rho\{\,\cdot\,,F\}$, one finds
\begin{equation}
 X_{\rho_0}=-\tau\partial_y.\label{mod}
\end{equation}
Indeed $\partial_I\Pi^{Iy}=-\partial_i R^i=-\tau$ and $\partial_I\Pi^{Ii}=0$. The modular character of $\mathfrak g_C$ is $\vartheta(V)=\operatorname{tr}\operatorname{ad}_V$, so $\vartheta(H)=\tau$, $\vartheta(T_i)=0$. At $x=0$ the tensor vanishes but $X_{\rho_0}$ from equation \eqref{mod} does not if $\tau\ne0$. If $\tau\ne0$, no smooth Hamiltonian can remove this representative globally, since $\{h,F\}|_{x=0}=0$ for all smooth $h,F$. More generally, for a positive change of density $\rho'=e^h\rho_0$, the product rule for divergence gives
\begin{equation}
 X_{\rho'}(F)=X_{\rho_0}(F)+\{h,F\}.
 \label{eq:change-density}
\end{equation}
Thus the obstruction is precisely to a globally smooth positive invariant density when $\tau\ne0$. For $\tau=0$, the original density is invariant. The affine case $d=1$, $C=1$ has the additional property
\begin{equation}
 H^0_\Pi(U)=\mathbb R,\qquad H^1_\Pi(U)=\mathbb R[\partial_y],\qquad H^2_\Pi(U)=0.\label{cohom}
\end{equation}
For clarity, a Poisson vector field $P\partial_y+Q\partial_x$ obeys $Q-xQ_x-xP_y=0$. Hence $Q=xq$, $P_y=-xq_x$, and $P(y,0)$ is constant. After subtracting that constant times $\partial_y$, the field is the Hamiltonian $\{h,\cdot\}$ of a smooth $h$ satisfying $h_x=-P/x$, $h_y=q$. The compatibility condition is exactly $P_y=-xq_x$. For a bivector $K\partial_y\wedge\partial_x$, take $Q=K(y,0)$ and choose $P_y=-(K-K(y,0))/x$. Then the Lie derivative of $\Pi$ equals the prescribed bivector. This proves the last assertion, and continuity across $x=0$ gives $H^0$. Smooth division follows from $Q(y,x)=x\int_0^1 Q_x(y,tx)dt$ and the identical formula for $P$ after subtracting its constant restriction. The closed one-form defining $h$ has a primitive on the contractible half-plane. Note that the equation~\eqref{cohom} is an explicit computation on the positive half-plane.

For the simplest affine target the regular sectors $x>0$ and $x<0$ admit a useful physical interpretation in terms of the constrained scalar field. In either sector $r_x=\log|x|$ satisfies $\{y,r_x\}=1$, whereas no such smooth variable extends across $x=0$. The scalar constraint implies $\partial_\sigma x=x A_{\sigma H}$ in the conventions above. For smooth finite $A_{\sigma H}$, $x(\sigma)=x(0)\exp(\int_0^\sigma A_{\sigma H}\,d\sigma')$. A path starting at nonzero $x$ preserves its sign, and a path starting at $x=0$ stays there. The rank-zero backgrounds are therefore separate classical sectors of the constraint, rather than points that can be reached by a regular gauge transformation from a nonzero leaf. Nevertheless, the quantized algebra considered here consists of smooth symbols on the full positive half-plane; it is not defined by throwing away the zero-rank sector.

\section{Residual BV obstruction and source topology}\label{sec:bulk}

Before introducing the residual BV complex, let us briefly describe the gauge algebra of the BF theory associated with the linear Poisson structure. Let $\{T_I\}=\{H,T_i\}$ be a basis of $\mathfrak{g}_C$, with structure constants 
$f_{IJ}{}^K$ defined by
\begin{equation}
 [T_I,T_J]=f_{IJ}{}^K T_K.
 \label{eq:BF-Lie-algebra}
\end{equation}
The infinitesimal gauge transformations of the classical BF fields are
\begin{align}
 \delta_\epsilon A
 &=d_A\epsilon
 =d\epsilon+[A,\epsilon],\\
 \delta_\epsilon B
 &=-\operatorname{ad}^*_\epsilon B,
 \label{eq:BF-gauge-transformations}
\end{align}
where $\epsilon\in\Omega^0(\Sigma,\mathfrak{g}_C)$ is the infinitesimal gauge parameter, $d_A=d+[A,\cdot]$ is the covariant exterior derivative, and 
$\operatorname{ad}^*$ denotes the coadjoint representation, defined by
\begin{equation}
 \langle\operatorname{ad}^*_V B,W\rangle
 =-\langle B,[V,W]\rangle,
 \qquad V,W\in\mathfrak{g}_C.
 \label{eq:BF-coadjoint-action}
\end{equation}
The gauge transformations close off shell according to the Lie algebra
\begin{equation}
 [\delta_{\epsilon_1},\delta_{\epsilon_2}]
 =\delta_{[\epsilon_1,\epsilon_2]},
 \label{eq:BF-gauge-algebra}
\end{equation}
without using the classical equations of motion.
Indeed, $\delta_\epsilon F_A=[F_A,\epsilon]$, and hence
\begin{equation}
 \delta_\epsilon\langle B,F_A\rangle
 =\langle B,[\epsilon,F_A]+[F_A,\epsilon]\rangle=0.
\end{equation}
For fixed gauge parameters the commutator on $A$ equals
$[d_A\epsilon_1,\epsilon_2]-[d_A\epsilon_2,\epsilon_1]=d_A[\epsilon_1,\epsilon_2]$. On $B$ it equals
$-[\operatorname{ad}^*_{\epsilon_1},\operatorname{ad}^*_{\epsilon_2}]B=-\operatorname{ad}^*_{[\epsilon_1,\epsilon_2]}B$. The boundary term of the PSM is treated with boundary conditions compatible with these transformations.

Introducing the Grassmann-odd ghost field $c=c^I T_I\in\Omega^0(\Sigma,\mathfrak{g}_C)$ of ghost number one, the corresponding BRST differential $s$ is given by
\begin{align}
 sA&=dc+[A,c],\\
 sB&=-\operatorname{ad}^*_c B,\\
 sc&=-\frac{1}{2}[c,c].
 \label{eq:BF-BRST-differential}
\end{align}
In components, these transformations read
\begin{align}
 sA^I&=dc^I+f_{JK}{}^I A^J c^K,\\
 sB_I&=f_{JI}{}^K c^J B_K,\\
 sc^I&=-\frac{1}{2}f_{JK}{}^I c^J c^K.
 \label{eq:BF-BRST-components}
\end{align}
Here the component BRST differential commutes with the ordinary spacetime derivative. The nilpotency on $A$ follows from
\begin{equation}
 s^2A=d_A sc+[sA,c]
 =-\tfrac12d_A[c,c]+[d_Ac,c]=0.
\end{equation}
For $B$ and $c$, one obtains in components
\begin{align}
 s^2B_I&=-\tfrac12 f_{JI}{}^K f_{LM}{}^J c^L c^M B_K
 -f_{JI}{}^K f_{LK}{}^N c^J c^L B_N=0,\notag\\
 s^2c^I&=\tfrac12 f_{JK}{}^I f_{LM}{}^J c^L c^M c^K=0,
\end{align}
where the cancellations are the Jacobi identity and its coadjoint representation. Thus $s^2=0$ off shell.

For the particular Lie algebra $\mathfrak{g}_C$ introduced in Section~2, writing
\begin{equation}
 A=A^0H+A^iT_i,\qquad
 c=c^0H+c^iT_i,\qquad
 B=(y,x_i),
\end{equation}
the nonvanishing Lie brackets are $[H,T_i]=C_{ji}T_j$. 
Consequently, the BRST transformations take the explicit 
form
\begin{align}
 sA^0&=dc^0,\\
 sA^i&=dc^i+C_{ij}(A^0c^j-A^jc^0),\\
 sc^0&=0,\\
 sc^i&=-c^0C_{ij}c^j,\\
 sy&=-c^iC_{ji}x_j,\\
 sx_i&=c^0C_{ji}x_j.
 \label{eq:BF-affine-BRST}
\end{align}
In particular, the locus $x_i=0$, contained in the zero-rank locus $C^Tx=0$, is invariant under the BRST differential.

The BV extension can be formulated geometrically as an odd cotangent lift. Let $z^\alpha$ denote graded coordinates on a space of fields and ghosts, and let 
$z^+_\alpha$ denote their BV-conjugate antifields, with
\begin{equation}
 \operatorname{gh}(z^+_\alpha)
 =-1-\operatorname{gh}(z^\alpha),\qquad
 |z^+_\alpha|=|z^\alpha|+1\pmod{2},
 \label{eq:BF-antifield-grading}
\end{equation}
where $\operatorname{gh}$ and $|\cdot|$ denote the ghost number and Grassmann parity, respectively. For a degree-one homological vector field
\begin{equation}
 Q=Q^\alpha(z)\frac{\partial}{\partial z^\alpha},
 \qquad Q^2=0,
\end{equation}
its odd cotangent lift is generated by the BV Hamiltonian
\begin{equation}
 S_Q=\sum_\alpha(-1)^{|z^\alpha|}
 z^+_\alpha Q^\alpha(z),
 \label{eq:BF-BV-cotangent-lift}
\end{equation}
in the antibracket convention adopted here. The Hamiltonian differential acts on the base coordinates as
\begin{equation}
 (S_Q,z^\alpha)=Q^\alpha(z).
\end{equation}
Since the cotangent lift preserves the graded Lie bracket of vector fields, the nilpotency of $Q$ implies
\begin{equation}
 \frac{1}{2}(S_Q,S_Q)=0.
 \label{eq:BF-cotangent-CME}
\end{equation}

In the continuum BF theory, the natural graded base space for this construction is
$\Omega^\bullet(\Sigma,\mathfrak{g}_C)[1]$, with connection superfield $\mathbf A$ and homological vector field
\begin{equation}
 Q\mathbf A=-d\mathbf A
 -\frac{1}{2}[\mathbf A,\mathbf A],
 \label{eq:BF-continuum-Q}
\end{equation}
in the total-degree superfield convention in which source forms are placed to the left of field coefficients and $Q(\alpha\otimes z)=(-1)^{\deg\alpha}\alpha\otimes Qz$ for source forms $\alpha$. In particular, the degree-zero form component gives $sc=-[c,c]/2$, and the one-form component gives $-sA=-dc-[A,c]$, in agreement with relations \eqref{eq:BF-BRST-differential}. Extending $d$ and $Q$ as odd operators gives $Qd=-dQ$, so that
\begin{equation}
 Q^2\mathbf A=dQ\mathbf A-[Q\mathbf A,\mathbf A]=0
\end{equation}
by the graded Jacobi identity and the graded Leibniz rule. Its odd cotangent partner is the dual superfield $\mathbf B$. In this convention the cotangent Hamiltonian is $S_{\rm BV}=\langle\mathbf B,Q\mathbf A\rangle_\Sigma$, with the signs of the cotangent pairing fixed by equation \eqref{eq:BF-BV-cotangent-lift}. For example, the two-form component of $Q\mathbf A$ contains $-F_A$, and the scalar dual coefficient contributes $+\int_\Sigma\langle B,F_A\rangle$ by the sign for an odd connection coefficient. This Hamiltonian has the classical BF action as its antifield-independent, ghost-free part. On closed sources or on the Lagrangian boundary conditions given below the corresponding cotangent CME holds. On general boundaries the boundary term in the BV--BFV identity must instead be retained. Passing to the cohomology-ring model eliminates the source differential $d$ and replaces 
the exterior product by the cup product, leading to the finite-dimensional residual BV construction discussed below.

\subsection{The residual modular mechanism for Lie algebras}
\label{sec:generalresmod}

The residual BV obstruction for the affine Jacobi models considered here is a particular instance of the relation between the modular class of a target and the quantum master equation of the finite-dimensional AKSZ model \cite{BMZ,BCM}. The corresponding unimodularity problem for tensor products of commutative differential graded algebras and $L_\infty$ algebras was studied in \cite{BraunLazarev}. We formulate the mechanism in the conventions of the residual BF complex used here and distinguish the unrestricted dual Lie algebra from its open restrictions, as required by the positive poissonization.

Let $\mathfrak g$ be a finite-dimensional real Lie algebra with basis $\{T_I\}$ and structure constants $[T_I,T_J]=f_{IJ}{}^K T_K$. Its modular character is the linear functional
\begin{equation}
 \vartheta:\mathfrak g\longrightarrow\mathbb R,
 \qquad \vartheta(X)=\operatorname{tr}(\operatorname{ad}_X),
 \qquad \vartheta(T_I)=f_{IJ}{}^J.
 \label{eq:genres-character}
\end{equation}
The adjoint representation property gives
\begin{align}
 (d_{\rm CE}\vartheta)(X,Y)
 &=-\vartheta([X,Y])\notag\\
 &=-\operatorname{tr}[\operatorname{ad}_X,\operatorname{ad}_Y]=0,
 \label{eq:genres-closed}
\end{align}
where $d_{\rm CE}$ denotes the Chevalley--Eilenberg differential with trivial real coefficients. Thus $\vartheta$ defines a class in $H^1(\mathfrak g,\mathbb R)$. Since $d_{\rm CE}$ vanishes on constant degree-zero cochains, $[\vartheta]=0$ if and only if $\vartheta=0$, which is the unimodularity condition for $\mathfrak g$.

Let $\Sigma$ be a connected compact oriented surface. For a closed surface take $K=H^\bullet(\Sigma;\mathbb R)$ with its cup product. For a surface with nonempty boundary, the two homogeneous Lagrangian boundary conditions described below give either the absolute ring $K=H^\bullet(\Sigma;\mathbb R)$ or the relative ring $K=H^\bullet(\Sigma,\partial\Sigma;\mathbb R)$ for the connection variables. The latter is generally nonunital. In each case the finite-dimensional residual BV space is the odd cotangent space
\begin{equation}
 \mathcal F_K=T^*[-1]\big((K\otimes\mathfrak g)[1]\big).
 \label{eq:genres-space}
\end{equation}
For a closed surface the cotangent partner is represented using the pairing $K^k\otimes K^{2-k}\to\mathbb R$ given by evaluation of the cup product on $[\Sigma]$. On a surface with boundary it is represented by the complementary relative or absolute cohomology, respectively, using the Poincar\'e--Lefschetz pairing
\begin{equation}
 H^k(\Sigma;\mathbb R)\otimes H^{2-k}(\Sigma,\partial\Sigma;\mathbb R)
 \longrightarrow\mathbb R,
 \qquad (\alpha,\beta)\longmapsto\int_\Sigma\alpha\smile\beta.
\end{equation}
In the fixed-$B$ model a constant invariant boundary value $B_0$ is prescribed. The cotangent variables represent the shifted dual fields. We use the finite-dimensional cohomology-ring AKSZ model of \cite{AKSZ,BMZ}, with the cotangent signs from equation \eqref{eq:BF-BV-cotangent-lift}. The homological vector field and residual BV Hamiltonian are
\begin{equation}
 Q\mathbf A=-\tfrac12[\mathbf A,\mathbf A],\qquad
 S_K=\langle\mathbf B,Q\mathbf A\rangle_K.
 \label{resaction}
\end{equation}
The bracket includes the cup product on $K$, and the pairing in equation \eqref{resaction} denotes the signed odd cotangent pairing. In the fixed-$B$ model $\mathbf B$ in this pairing is the shifted dual variable. The flat cotangent BV Laplacian $\Delta$ is normalized by $\Delta S_K=\operatorname{div}Q$, as in the preceding construction. We write $s_K=(S_K,\cdot)$.

The first question is whether the residual gauge symmetry survives quantization with this measure. For the absolute connection ring $K=H^\bullet(\Sigma;\mathbb R)$, the residual action from equation \eqref{resaction} satisfies
\begin{equation}
 \tfrac12(S_K,S_K)=0,\qquad
 \Delta S_K=\chi(\Sigma)\vartheta(c),
 \qquad \vartheta(c)=c^I f_{IJ}{}^J,
 \label{eq:genres-anomaly}
\end{equation}
where $c=c^I T_I$ is the coefficient of the unit in $K^0$.
For a closed source, suppose that the residual field domain contains a constant invariant scalar background $B_0\in\mathfrak g^*$, with all the other nonghost residual variables zero. For a source with boundary, prescribe this invariant value in the fixed-$B$ condition. In both cases invariance means
\begin{equation}
 \operatorname{ad}_X^*B_0=0\quad\text{for every }X\in\mathfrak g,
 \qquad\text{or equivalently}\qquad B_0\in[\mathfrak g,\mathfrak g]^\circ,
 \label{eq:genres-background}
\end{equation}
where the superscript $\circ$ denotes the annihilator in $\mathfrak g^*$.
If $\chi(\Sigma)\vartheta\ne0$, the ghost-number-one class $[\Delta S_K]$ is nonzero in the residual BV complex of smooth functions or formal Taylor functions near that background. In particular, no ghost-number-zero counterterm in that complex solves the first-order quantum master equation. If $\chi(\Sigma)\vartheta=0$, the uncorrected action $S_K$ satisfies the finite-dimensional quantum master equation for the specified Laplacian.

To derive these results, first note that the graded Jacobi identity of $K\otimes\mathfrak g$ gives $Q^2=0$. The odd cotangent lift preserves the graded Lie bracket of vector fields and hence the Hamiltonian from equation \eqref{resaction} satisfies the classical master equation.

Let $\{e_{k\alpha}\}_{\alpha=1}^{b_k}$ be a homogeneous basis of $K^k$, with $b_k=\dim K^k$. The expansion of the residual connection superfield in the convention of source forms placed to the left reads
\begin{equation}
 \mathbf A=c+\sum_{k=1}^2\sum_{\alpha=1}^{b_k}
 e_{k\alpha}a_{k\alpha}^I T_I,
 \qquad \operatorname{gh}(a_{k\alpha}^I)=1-k.
\end{equation}
The parity of $a_{k\alpha}^I$ is $1-k$ modulo two. Using the Koszul sign for moving a ghost past a basis element of degree $k$ in equation \eqref{resaction}, the components of $Q$ are
\begin{align}
 Qc^I&=-\tfrac12 f_{JL}{}^I c^Jc^L,\notag\\
 Qa_{k\alpha}^I&=-f_{JL}{}^I c^J a_{k\alpha}^L+R_{k\alpha}^I,
 \qquad k>0,
 \label{eq:genres-Qcomponents}
\end{align}
where $R_{k\alpha}^I$ involves only coefficients of strictly positive cohomological degrees whose sum is $k$. In particular, $R_{k\alpha}^I$ does not depend on coefficients of degree $k$. Left differentiation with respect to $a_{k\alpha}^I$ gives
\begin{align}
 \sum_I\frac{\partial_l(Qa_{k\alpha}^I)}{\partial a_{k\alpha}^I}
 &=-(-1)^{1-k} f_{JI}{}^I c^J\notag\\
 &=(-1)^k\vartheta(c).
 \label{eq:genres-diagonal}
\end{align}
For the constant ghost the same calculation gives
\begin{align}
 \sum_I\frac{\partial_l(Qc^I)}{\partial c^I}
 &=-\tfrac12\big(f_{IL}{}^I c^L-f_{JI}{}^I c^J\big)\notag\\
 &=f_{JI}{}^I c^J=\vartheta(c).
\end{align}
The flat Berezin divergence of the odd vector field is the sum of these left diagonal derivatives. Therefore,
\begin{equation}
 \Delta S_K=\operatorname{div}Q
 =\sum_{k=0}^2(-1)^k b_k\,\vartheta(c)
 =\chi(\Sigma)\vartheta(c),
 \label{eq:genres-divergence}
\end{equation}
where the last equality uses the absolute Betti numbers. Also, by equation \eqref{eq:genres-closed},
\begin{equation}
 s_K(\Delta S_K)=-\tfrac12\chi(\Sigma)\vartheta([c,c])=0.
\end{equation}

To establish non-exactness, restrict the residual variables to $\mathbf A=c$ and the physical scalar dual field to $B_0$, setting all other coefficients to zero. For the fixed-$B$ model the same restriction means that all shifted dual coefficients vanish. The connection vector field preserves this subspace, since the bracket of constant cochains is constant. Its cotangent lift also preserves it. Indeed, at $\mathbf A=c$, the linearization of $Q$ in equation \eqref{eq:genres-Qcomponents} is block diagonal in the cohomological degree: the terms $R_{k\alpha}^I$ are at least quadratic in positive-degree coefficients, and the derivative of $-f_{JL}{}^I c^J a_{k\alpha}^L$ with respect to $c^J$ vanishes there. The cotangent variations are linear in the dual coefficients and involve the graded transpose of this linearization. In particular, the scalar dual variable in the closed case pairs with the degree-two connection coefficient, so its coadjoint variation is
\begin{equation*}
 s_K(B_0)_J=c^I f_{IJ}{}^K (B_0)_K=0
\end{equation*}
by equation \eqref{eq:genres-background}, and the other dual variations vanish when their corresponding coefficients are set to zero. In the fixed-$B$ model the zero section of the shifted cotangent bundle is invariant. Thus restriction defines a cochain map
\begin{equation}
 \iota_{B_0}^*:(\mathcal O(\mathcal F_K),s_K)
 \longrightarrow(C^\bullet(\mathfrak g,\mathbb R),d_{\rm CE}),
 \label{eq:genres-cochainmap}
\end{equation}
where $\mathcal O(\mathcal F_K)$ denotes the residual functions near the specified background. If a ghost-number-zero function $F$ satisfied $\Delta S_K=s_KF$, then
\begin{equation}
 \chi(\Sigma)\vartheta(c)=d_{\rm CE}(\iota_{B_0}^*F)=0,
\end{equation}
since $\iota_{B_0}^*F$ is a scalar degree-zero cochain. This contradicts the hypothesis. The first-order equation for a formal quantum action $S_{K,\hbar}=S_K+\hbar S_1+O(\hbar^2)$ is
\begin{equation}
 (S_K,S_1)=i\Delta S_K.
 \label{eq:genres-firstorder}
\end{equation}
It cannot be solved under the stated non-exactness condition. Conversely, if $\chi(\Sigma)\vartheta=0$, both terms in the quantum master equation $\tfrac12(S_K,S_K)-i\hbar\Delta S_K=0$ vanish separately.

\subsection{Dependence on the residual boundary conditions}
\label{sec:genres-boundary}

On a surface with boundary we specify homogeneous Lagrangian boundary conditions instead of applying a closed-surface formula to arbitrary BFV states. In the fixed-$B$ condition the boundary scalar is fixed at an invariant $B_0$, its other superfield components are set to zero, and $\mathbf A$ varies. The boundary variation is cancelled by subtracting $\int_{\partial\Sigma}\langle B_0,A\rangle$ from the BF action, if one uses the curvature form of equation \eqref{bf}. Invariance of $B_0$ implies $\langle B_0,[A,A]\rangle=0$; its remaining contribution $\int_\Sigma\langle B_0,dA\rangle$ is precisely the boundary term. The shifted dual fields are relative, the connection ring is absolute, so the residual result in Section~\ref{sec:generalresmod} applies.

Let $\Sigma$ be connected with nonempty boundary and fix $\mathbf A|_{\partial\Sigma}=0$, allowing $\mathbf B$ to vary. For the relative connection ring $K_{\rm rel}=H^\bullet(\Sigma,\partial\Sigma;\mathbb R)$, the residual cotangent action satisfies
\begin{equation}
 \tfrac12(S_{K_{\rm rel}},S_{K_{\rm rel}})=0,
 \qquad \Delta S_{K_{\rm rel}}=0,
 \label{eq:genres-relative}
\end{equation}
independently of the modular character of $\mathfrak g$.

The reason for the absence of the anomaly in this polarization is particularly transparent. The classical master equation follows again from the graded Jacobi identity and the cotangent lift. Since $H^0(\Sigma,\partial\Sigma;\mathbb R)=0$, the relative connection superfield has no constant ghost. A term in $Qa_{k\alpha}^I$ is a product of coefficients of strictly positive degrees with sum $k$ while each factor has degree strictly less than $k$. Consequently, every left diagonal derivative vanishes,
\begin{equation}
 \operatorname{div}Q_{\rm rel}
 =\sum_{k,\alpha,I}\frac{\partial_l(Q_{\rm rel}a_{k\alpha}^I)}{\partial a_{k\alpha}^I}=0.
\end{equation}

For a surface of genus $g$ with $b\geq1$ boundary components, the fixed-$B$ anomaly is $(2-2g-b)\vartheta(c)$, whereas the fixed-$A$ anomaly is zero. Thus the retention or elimination of the constant ghost by the boundary conditions is essential, even on the same source topology. These results refer to the specified finite-dimensional complexes and do not establish the continuum modified QME with boundary states.

In the gauge-fixed path-integral language, the divergence in equation \eqref{eq:genres-anomaly} measures the infinitesimal failure of the flat residual Berezin measure to be invariant under the BRST vector field. Its coefficient counts the alternating contributions of the residual worldsheet modes, not the number of local particles. Fixing the connection at the boundary removes the constant gauge ghost from this complex; fixing the dual scalar does not. This explains why changing the boundary condition can eliminate the residual contribution without changing the gauge Lie algebra. The argument concerns the residual measure only, and does not include determinants of non-residual modes or possible boundary and corner contributions.

\subsection{Restricted dual targets and residual counterterms}
\label{sec:genres-counterterms}

The non-exactness established in Section~\ref{sec:generalresmod} cannot be extended to arbitrary open subsets of $\mathfrak g^*$. We now give a criterion in terms of coadjoint geometry for the closed-source residual model. Let $V\subset\mathfrak g^*$ be an open domain for the scalar zero-mode $B$. Here $B$ is the ghost-number-zero dual coefficient conjugate to the connection coefficient in $H^2(\Sigma)\otimes\mathfrak g$, of ghost number $-1$. Although $B$ is a cotangent coordinate in this presentation, it is the scalar field zero-mode in the usual BF field interpretation, not a positive- or negative-ghost-number antifield. A counterterm $h(B)$ below is a function on this finite-dimensional residual field space, not a local continuum counterterm. Let $B_I=\langle B,T_I\rangle$ and define the vector fields acting on $C^\infty(V)$ by
\begin{equation}
 \mathcal V_X(B)=-\operatorname{ad}_X^*B,
 \qquad \mathcal V_{T_I}=f_{IJ}{}^K B_K\frac{\partial}{\partial B_J}.
 \label{eq:genres-coadjoint}
\end{equation}
The minus sign is consistent with the BRST transformation of the scalar dual field in equation \eqref{eq:BF-BRST-components}. These vector fields satisfy $[\mathcal V_X,\mathcal V_Y]=\mathcal V_{[X,Y]}$, giving an infinitesimal representation on $C^\infty(V)$ even if the open set is not globally invariant under the group action.

We can now formulate the counterterm problem directly as a gauge-cohomology problem. For a closed connected surface with $\chi(\Sigma)\ne0$, consider the cohomology-ring residual BF complex over $V$, with the scalar zero-mode in $V$ and containing the slice with arbitrary scalar $B\in V$, constant ghost $c$, and all other coefficients zero. The residual anomaly is exact in its smooth BV complex if and only if the constant-coefficient cocycle $X\mapsto\vartheta(X)$ is exact in $C^\bullet(\mathfrak g,C^\infty(V))$. Equivalently, there exists a smooth scalar function $h$ on $V$ such that
\begin{equation}
 \mathcal V_Xh=\vartheta(X),\qquad X\in\mathfrak g.
 \label{eq:genres-scalar-equation}
\end{equation}
In this case the quantum action $S_K+i\hbar\chi(\Sigma)h(B)$ satisfies the residual QME exactly. A necessary pointwise condition for the existence of $h$ is
\begin{equation}
 \vartheta|_{\mathfrak g_B}=0,
 \qquad \mathfrak g_B=\{X\in\mathfrak g:\operatorname{ad}_X^*B=0\},
 \qquad B\in V.
 \label{eq:genres-stabilizer}
\end{equation}

To see why the condition is both necessary and sufficient, restrict first to the constant-ghost and scalar dual slice. The differential reduces to
\begin{equation}
 s_Kc^I=-\tfrac12 f_{JL}{}^I c^Jc^L,
 \qquad s_K B_J=c^I f_{IJ}{}^K B_K.
\end{equation}
This slice is invariant: the bracket of two unit cochains has degree zero, and the scalar dual variable pairs only with the degree-two connection coefficient. In the cotangent Hamiltonian only the term linear in the degree-two connection coefficient and in $c$ contributes to its scalar dual variation there. Thus restriction is a cochain map to $C^\bullet(\mathfrak g,C^\infty(V))$ with the representation from equation \eqref{eq:genres-coadjoint}. The cocycle remains closed by equation \eqref{eq:genres-closed}. If $\Delta S_K=s_K F$ with $\operatorname{gh}F=0$, restriction gives
\begin{equation}
 \chi(\Sigma)\vartheta(c)=c^I\mathcal V_{T_I}(F|_{B,c}).
\end{equation}
The restricted degree-zero cochain $F|_{B,c}$ depends only on $B$, so $h=(F|_{B,c})/\chi(\Sigma)$ satisfies equation \eqref{eq:genres-scalar-equation}. Conversely, let $a_2^L$ denote the connection coefficient of the generator of $H^2(\Sigma;\mathbb R)$ normalized by integration to one. Its parity is odd, and its conjugate coefficient is $B_L$. From the signed cotangent Hamiltonian in equation \eqref{eq:BF-BV-cotangent-lift}, the terms containing $B_I$ in $S_K$ are
\begin{equation*}
 -B_I Qa_2^I=B_I f_{JL}{}^I c^J a_2^L-B_I R_2^I.
\end{equation*}
Here $R_2^I$ depends only on degree-one connection coefficients, and the remaining terms in $S_K$ do not depend on $a_2^L$. Right differentiation of the first term with respect to $a_2^L$, in the adopted antibracket convention, gives $(S_K,B_L)=c^J f_{JL}{}^I B_I$ on the full residual space. In particular,
\begin{equation*}
 (S_K,h(B))=c^J f_{JL}{}^I B_I\partial_{B_L}h
 =c^J\mathcal V_{T_J}h=\vartheta(c).
\end{equation*}
Therefore a function $h$ solving equation \eqref{eq:genres-scalar-equation} obeys
\begin{equation}
 (S_K,h)=\vartheta(c),\qquad (h,h)=0,\qquad \Delta h=0,
\end{equation}
where the last two equalities follow because $h$ depends only on cotangent variables. In fact, for $C_h=i\hbar\chi(\Sigma)h(B)$, the QME gives
\begin{align*}
 \tfrac12(S_K+C_h,S_K+C_h)-i\hbar\Delta(S_K+C_h)
 &=\tfrac12(S_K,S_K)+(S_K,C_h)+\tfrac12(C_h,C_h)\\
 &\quad-i\hbar\Delta S_K-i\hbar\Delta C_h\\
 &=i\hbar\chi(\Sigma)\vartheta(c)-i\hbar\chi(\Sigma)\vartheta(c)=0.
\end{align*}
There are no further terms in $\hbar$ in this equation. Finally, for $X\in\mathfrak g_B$, $\mathcal V_Xh(B)=0$, implying equation \eqref{eq:genres-stabilizer}.

In components the scalar equation is
\begin{equation}
 f_{IJ}{}^K B_K\frac{\partial h}{\partial B_J}=f_{IJ}{}^J.
\end{equation}
It is the condition that the modular cocycle becomes a coboundary after allowing functions of the scalar dual field as coefficients. At an invariant background, $\mathfrak g_{B_0}=\mathfrak g$, and equation \eqref{eq:genres-stabilizer} recovers the non-exactness test of the residual result in Section~\ref{sec:generalresmod}. The stabilizer condition alone is not asserted to be sufficient for a global smooth solution on $V$: periods along the coadjoint orbits and the smooth dependence of orbitwise primitives on transverse coordinates must also be considered. The criterion concerns smooth counterterms on the given open domain and not the construction of local continuum BV counterterms.

\subsection{Application to the affine Jacobi models}
\label{sec:genres-affine}

For the Lie algebra $\mathfrak g_C=\mathbb RH\ltimes_C\mathbb R^d$ introduced in Section~\ref{sec:geom}, the brackets $[H,T_i]=C_{ji}T_j$ give
\begin{equation}
 \vartheta(H)=\operatorname{tr}C=\tau,\qquad
 \vartheta(T_i)=0,\qquad \vartheta(c)=\tau c^0.
\end{equation}
The rank-zero locus is $C^Tx=0$. In particular $B_0=(y_0,0)$ with $y_0>0$ is an invariant constant background in the positive poissonization.
For $K=H^\bullet(\Sigma;\mathbb R)$ on a connected closed surface or on a surface with the invariant fixed-$B$ boundary condition,
\begin{equation}
 \tfrac12(S_K,S_K)=0,\qquad \Delta S_K=\chi(\Sigma)\tau c^0.
 \label{resan}
\end{equation}
If $\chi(\Sigma)\tau\ne0$, the term in equation \eqref{resan} is non-exact near the invariant backgrounds $B_0=(y_0,0)$, $y_0>0$. If $\chi(\Sigma)\tau=0$, $S_K$ satisfies the residual QME without a counterterm. For the fixed-$A$ boundary condition the residual anomaly vanishes independently of $\tau$.

These expressions are obtained by substituting the character $\vartheta(c)=\tau c^0$ into equation \eqref{eq:genres-anomaly}, and using equation \eqref{eq:genres-relative} when the connection is fixed at the boundary.

For the one-dimensional affine case $C=1$, the sphere, disk with fixed $B$, and closed genus-$g$ surface have coefficients $2c^0$, $c^0$, and $(2-2g)c^0$, respectively. A torus and annulus have zero coefficient, as does the disk with fixed $A$. On either regular component $x>0$ or $x<0$, the modular vector field is $X_{\rho_0}=\{\log|x|,\cdot\}$. In the closed-source residual model $s_K x=c^0x$, and equation \eqref{eq:genres-scalar-equation} is solved by $h=\log|x|$. Hence
\begin{equation}
 S_{K,\hbar}=S_K+i\hbar\chi(\Sigma)\log|x|
 \label{leafcounter}
\end{equation}
solves the residual QME exactly on the corresponding open residual domain. Here $x$ denotes the scalar zero-mode with nonzero body. In the matrix family the same construction works locally with a smooth function $h(x)$ such that $E h=\tau$, where $E=(C^Tx)\cdot\partial_x$, since $s_K h=c^0 E h$. Wherever $E\ne0$ a flow-box coordinate $t$ satisfies $Et=1$ locally, so $h=\tau t$ is a solution. When $\chi(\Sigma)\tau\ne0$, the invariant-background test excludes a smooth solution on all of $U$.

The nonzero linear Jacobi bivector considered in Section~\ref{sec:nonzero} gives, in straightened Poisson coordinates, the Lie algebra $\mathfrak{aff}(\mathbb R)\oplus\mathbb RW$, with $[H,T]=T$ and $W$ central. Consequently,
\begin{equation}
 \vartheta(H)=1,\qquad \vartheta(T)=\vartheta(W)=0,
 \qquad \Delta S_K=\chi(\Sigma)c^H
\end{equation}
for the absolute residual connection ring. The invariant backgrounds are $B_0=(y_0,0,w_0)$, $y_0>0$. On the regular components the scalar equation is solved by $h=\log|u|$ since $s_Ku=c^H u$. Both affine Jacobi models therefore realize the same residual modular mechanism in their respective BF coordinates, despite having inequivalent homogeneous Poisson structures. The quantum BFV reductions constructed in Sections~\ref{sec:reduction} and \ref{sec:nonzero} nevertheless exist also over the rank-zero strata. This coexistence is a property of the explicit interval complexes constructed below, not a general quantum reduction theorem for all Lie algebras.

For the affine scalar zero-mode, the counterterm has a simple measure interpretation. In the convention $\exp(iS_{K,\hbar}/\hbar)$, equation \eqref{leafcounter} gives the formal factor
\begin{equation}
 e^{iS_{K,\hbar}/\hbar}=e^{iS_K/\hbar}|x|^{-\chi(\Sigma)}.
 \label{eq:hep-residual-weight}
\end{equation}
The logarithm may be taken relative to a fixed nonzero reference scale if $x$ is dimensionful; this changes only an overall normalization. For a sphere this factor behaves as $|x|^{-2}$ near the singular sector, and for a torus it is one. It is a factor in the residual BV weight, not a normalizable probability density or an evaluation of the continuum partition function. It makes explicit why the regular-domain solution cannot be promoted to a smooth counterterm at $x=0$ when $\chi(\Sigma)\ne0$. The same interpretation holds with $u$ in place of $x$ in the second affine example.

\section{Homogeneous endpoint deformation and modular trace}\label{sec:star}

We set $D=\partial_y$, $E=R$, and $\lambda=i\hbar/2$, with $\hbar$ a formal parameter. On $\mathcal A=C^\infty(U,\mathbb C)[[\hbar]]$ we define the differential star product
\begin{equation}
 F\star G=m\exp\{\lambda(D\otimes E-E\otimes D)\}(F\otimes G),\label{twist}
\end{equation}
where $m$ is ordinary multiplication. Since $D,E$ are commuting derivations, the operators $P_{ij}=D_iE_j-E_iD_j$ on the $i$th and $j$th factors of a triple tensor product commute. The Leibniz rule then gives
\begin{equation}
 (F\star G)\star H=F\star(G\star H)
 =m^{(3)}e^{\lambda(P_{12}+P_{13}+P_{23})}(F\otimes G\otimes H),
 \label{eq:zero-associativity}
\end{equation}
where $m^{(3)}$ multiplies the three factors. The exponent is a formal series in $\hbar$. On $x\ne0$ in the affine case this is the Moyal product in $(y,\log|x|)$, and it extends smoothly to $x=0$. We select this particular ordering rather than assert equality to every Kontsevich representative. The affine linear commutator and the modular twist are closely related to known affine-group deformation quantization \cite{Traces,Iochum,Mathieu}.

Let $Z=y\partial_y$. Then $[Z,D]=-D$, $[Z,E]=0$, and with $\mathcal Z=Z+\hbar\partial_\hbar$ the relations
\begin{align}
 [Z_1+Z_2+\hbar\partial_\hbar,\hbar P_{12}]&=0,\notag\\
 \mathcal Z(F\star G)&=(\mathcal ZF)\star G+F\star(\mathcal ZG)
 \label{eq:zero-grading}
\end{align}
follow directly from equation \eqref{twist}. Its integer-weight formal sector is an associative graded completion: for each fixed weight $m$, its elements are $F=\sum_{n\ge0}\hbar^n y^{m-n}f_n(x)$ with $\mathcal ZF=mF$, and the product of weights $m$ and $n$ has weight $m+n$. This sector should not be considered an associative algebra of weight-one functions at fixed $\hbar$. The latter have the exact Lie commutator
\begin{align}
 J_f\star J_g&=y^2fg+\lambda y(fE g-gE f)-\lambda^2(E f)(E g),\label{jprod}\\
 [J_f,J_g]_\star&=i\hbar J_{\{f,g\}_J}.\label{jcomm}
\end{align}
Every term of order at least three contains two $D$ derivatives on one factor and hence vanishes. This identity holds on the full half-space, including its singular points.

Let us examine whether the same measure that enters the modular calculation can define a cyclic functional of the quantum observables. For compactly supported coefficients of $F,G\in\mathcal A$ the flat integral $T(F)=\int_U F\rho_0$ satisfies
\begin{equation}
 T(F\star G)=T(G\star\sigma F),\qquad \sigma=\exp(-i\hbar\tau D).\label{twistedtrace}
\end{equation}
If $\tau\ne0$, no trace with a smooth strictly positive leading density exists on all of $U$, and $\sigma$ is outer in the unital formal algebra. It preserves the total homogeneous grading, acting on $J_f$ as $J_f-i\hbar\tau f$.

The twisted trace can be derived directly by integration by parts. The formal transposes for the flat integral are $D^t=-D$ and $E^t=-E-\tau$. Moving derivatives from the first argument in each term of the twist gives
\begin{align}
 T(F\star G)&=\int_U F\exp\{\lambda(D^t E-E^tD)\}G\,\rho_0\notag\\
 &=\int_U F e^{\lambda\tau D}G\,\rho_0,\qquad
 T(G\star F)=\int_U F e^{-\lambda\tau D}G\,\rho_0.
 \label{eq:zero-trace-proof}
\end{align}
All the differential operators in the exponent commute. Applying the second equality to $\sigma F$ instead of $F$, and transposing $\sigma=e^{-2\lambda\tau D}$, gives the first equality. This proves the relation \eqref{twistedtrace}. Cyclicity at first order for a smooth positive leading density $h\rho_0$ requires, for arbitrary compactly supported $F,G$ the following equation
\begin{equation}
 0=\int_U h\{F,G\}\rho_0=-\int_U F\partial_I(h\Pi^{IJ})\partial_J G\,\rho_0.
\end{equation}
Hence $\partial_I(h\Pi^{IJ})=0$. The $J=y$ equation is $R(h)+\tau h=0$. At $x=0$ this reduces to $\tau h(y,0)=0$, impossible for $\tau\ne0$ and $h>0$. Evaluation on $x=0$ is a surjective algebra map to $C^\infty(\mathbb R_+)[[\hbar]]$ with ordinary multiplication, since every $E^k$ with $k\ge1$ vanishes at the origin. An inner automorphism acts trivially on this commutative quotient, whereas $\sigma(y)=y-i\hbar\tau$. Finally the exponential commutes with $Z+\hbar\partial_\hbar$. All translations here are formal differential series and no complex translation of an arbitrary smooth function is assumed.

The flat functional $T$ therefore does not behave as an ordinary cyclic trace for a non-unimodular target. To leading order, its failure of cyclicity is
\begin{equation}
 T([F,G]_\star)=i\hbar\tau\int_U F D G\,\rho_0+O(\hbar^3).
 \label{eq:hep-trace-defect}
\end{equation}
It reflects the same measure divergence that enters the residual master equation. This does not identify $T$ with a physical thermal trace: neither a Hamiltonian nor a positive state with a KMS property has been specified. On a regular one-dimensional affine leaf the density $dy\,dx/|x|$ is the Darboux measure, and the Moyal product in $(y,r_x)$ is cyclic with this density for compactly supported symbols. The obstruction concerns extending a smooth positive cyclic density across the singular sector.

\section{A quantum BFV reduction on a subdivided interval}\label{sec:reduction}

In this section, we construct the quantum BFV complex associated with a finitely subdivided interval and explicitly compute its cohomology. We show that the degree-zero cohomology recovers the formal deformation algebra of the reduced symplectic groupoid, while the cohomology in nonzero degrees vanishes.

\subsection{The positive symplectic groupoid}

The connected simply connected group $G=\mathbb R\ltimes_C\mathbb R^d$ has multiplication $(a,b)(a',b')=(a+a',b+e^{aC}b')$. Use the global coordinates $(a,v)$ with $v=e^{-aC}b$, and conjugate momenta $(p_a,p)$, where $p$ is a column of $d$ components. On $T^*G$ take the canonical bracket $\{a,p_a\}=1$, $\{v_i,p_j\}=\delta_{ij}$. The source and target moment maps are
\begin{align}
 \mathsf s=(p_a-(Cv)\cdot p,\ p),\qquad
 \mathsf t=(p_a,\ e^{-aC^T}p).\label{st}
\end{align}
The source is anti-Poisson, the target Poisson, and their pullbacks commute. In fact, denoting their components by $(Y_-,X_-)$ and $(Y_+,X_+)$, the canonical brackets give
\begin{align}
 \{Y_\pm,X_\pm^i\}_{\rm can}&=\pm(C^TX_\pm)^i,\qquad
 \{X_\pm^i,X_\pm^j\}_{\rm can}=0,\notag\\
 \{Y_+,Y_-\}_{\rm can}&=\{Y_+,X_-^i\}_{\rm can}=\{X_+^i,X_-^j\}_{\rm can}=0,\notag\\
 \{Y_-,X_+^i\}_{\rm can}&=(C^TX_+)^i-(C^TX_+)^i=0.
 \label{eq:classical-endpoint-brackets}
\end{align}
For instance the coadjoint action on $\xi=(y,x)$ is $(y+x\cdot Cv,e^{-aC^T}x)$, so the second relation \eqref{st} has $\mathsf t=\operatorname{Ad}^*_g\mathsf s$. Define the open symplectic subgroupoid
\begin{equation}
 \Gamma=\{(g,\xi):\xi\in U,\ \operatorname{Ad}_g^*\xi\in U\}\subset T^*G.\label{groupoid}
\end{equation}
For fixed source, the fiber consists of $(a,v)$ with $y+x\cdot Cv>0$. This is convex in $v$ and contains the identity, including at $x=0$. Thus $\Gamma$ has connected simply connected source fibers. The standard interval reduction theorem for the PSM \cite{CFgroupoid}, identifies $\Gamma$ as the reduced classical phase space for cotangent paths in $U$ modulo endpoint-fixed homotopies. One can also integrate the BF constraint $d_uB+\operatorname{ad}^*_{A_u}B=0$ along the interval. If $g(u)$ solves $\dot g g^{-1}=-A_u$ and $g(0)=1$, the solution is $B(u)=\operatorname{Ad}^*_{g(u)}B(0)$, since $\dot B=-\operatorname{ad}^*_{A_u}B$. Its endpoint give relations \eqref{st}. In adapted coordinates a homotopy from the unit to a fixed arrow can be represented by a path in the convex source fiber. Any two such paths with the same endpoints are homotopic by linear interpolation of their adapted coordinates, which preserves the inequality. The convex fiber therefore ensures that the open target restriction introduces no extra homotopy sectors of these paths.

The reduced interval phase space retains a total holonomy and its dual momentum. In particular, at $C^Tx=0$ the coadjoint action on $(y,x)$ is trivial. For $d=1$, $C=1$, one has $X_+=X_-=0$ and $Y_+=Y_-=p_a>0$ when $p=0$, but the group coordinates $(a,v)$ are still unrestricted. These arrows are isotropy arrows: the scalar data agree at both ends but the holonomy is not eliminated by gauge transformations fixed at the two ends. They are not extra local excitations. Their presence is essential to understanding why a rank-zero target point does not force the interval reduction to be singular.

\subsection{Exact formal cohomology in adapted holonomy variables}

We now specify a finite-dimensional quantum model rather than infer quantum BFV cohomology from classical reduction. Divide the interval into $N\ge1$ links with group holonomies $g_j$. Internal vertex transformations are $g_j\mapsto h_jg_jh_{j-1}^{-1}$, $h_0=h_N=1$. The cotangent-lifted moment constraints match the covectors at adjacent ends. The total holonomy $g=g_N\cdots g_1$ and the internal prefixes $k_j=g_j\cdots g_1$ ($1\le j<N$) are global configuration coordinates. Their inverse is $g_j=k_jk_{j-1}^{-1}$ with $k_0=1$, $k_N=g$. Under the vertex transformations $k_j\mapsto h_jk_j$ and $g\mapsto g$. The cotangent lift is defined by equality of the canonical one-forms
\begin{equation}
 \sum_{j=1}^N\langle\xi_j,g_j^{-1}dg_j\rangle
 =p_a\,da+p\cdot dv+\sum_{\mu=1}^mP_\mu\,dq^\mu,
 \label{eq:holonomy-cotangent-lift}
\end{equation}
where $\xi_j$ is the covector in left trivialization and $m=(N-1)(d+1)$. To make the constraint explicit, put $\zeta_j=\operatorname{Ad}_{k_{j-1}^{-1}}^*\xi_j$. From $g_j=k_j k_{j-1}^{-1}$ we obtain
\begin{equation}
 g_j^{-1}dg_j=\operatorname{Ad}_{k_{j-1}}(k_j^{-1}dk_j-k_{j-1}^{-1}dk_{j-1}).
\end{equation}
The left hand side of equation \eqref{eq:holonomy-cotangent-lift} becomes
\begin{equation}
 \langle\zeta_N,g^{-1}dg\rangle+
 \sum_{j<N}\langle\zeta_j-\zeta_{j+1},k_j^{-1}dk_j\rangle.
\end{equation}
The Maurer--Cartan frames of the prefix groups are invertible, so $P=0$ is equivalent to $\zeta_j=\zeta_{j+1}$, or $\operatorname{Ad}_{g_j}^*\xi_j=\xi_{j+1}$. On that surface the common covector $\zeta_j=\xi_1$ is the total source and $\operatorname{Ad}_{k_j}^*\xi_1$ is the $j$th internal target. The change of cotangent coordinates preserves the canonical one-form and hence is canonical. For the infinitesimal internal transformation $V_\epsilon=V_\epsilon^\mu(q)\partial_{q^\mu}$, the moment is $\mu_\epsilon=P_\mu V_\epsilon^\mu(q)$. Left translation is free and transitive on each prefix group, so the matrix from Lie algebra parameters to $V_\epsilon^\mu$ is invertible. The zero constraint surface is consequently $P=0$, which is an adapted Abelian frame for the constraints, with $\{P_\mu,P_\nu\}=0$. Note that the original affine gauge algebra need not be Abelian.

Write $q=(a_j,v_j)_{j<N}$ for the internal coordinates of $k_j$, and let $z=(a,v,p_a,p)$ denote the reduced cotangent coordinates. On the constraint surface the internal positivity inequalities read $y+x\cdot Cv_j>0$, where $(y,x)=\mathsf s(z)$. For the formal quantum reduction choose the following open extension of this surface
\begin{equation}
 W=\{(z,q,P):z\in\Gamma,\ y+x\cdot Cv_j>0\ (j<N),\ P\in\mathbb R^{m}\},\quad m=(N-1)(d+1).\label{W}
\end{equation}
The extension $W$ and the restricted edge cotangent spaces have the same zero constraint surface in the adapted chart, their intersection being an open neighborhood of that surface in each. The choice of $W$ and the unrestricted internal momenta is auxiliary, and the quantization below is a formal model defined by this choice, not a proof that quantization in arbitrary edge charts or polarizations gives the same algebra. We choose $W$ specifically for the global radial contractions below. We do not identify the two open sets off the constraint surface, nor assume invariance of coordinate Moyal products under nonlinear changes of Darboux chart. The star product is the coordinate Moyal product in the canonical adapted chart, restricted as a formal differential product to $W$. We add odd ghosts $c^\mu$ of degree $+1$ and ghost momenta $b_\mu$ of degree $-1$, with Weyl ghost product $[c^\mu,b_\nu]_+=-i\hbar\delta^\mu_\nu$ (other ghost anticommutators vanish). These ghosts are distinct from the bulk constant ghosts of Section~\ref{sec:bulk}. Define the quantum BFV charge and differential by
\begin{equation}
 \widehat\Omega=-c^\mu P_\mu,\qquad \mathsf d=\frac{1}{i\hbar}[\widehat\Omega,\cdot]_{\rm gr}.
 \label{charge}
\end{equation}
The graded commutator is divisible by $\hbar$. The charge squares to zero since $\widehat\Omega\star\widehat\Omega=c^\mu c^\nu P_\mu P_\nu=0$ by antisymmetry. The elementary graded commutators are
\begin{align}
 [\widehat\Omega,q^\mu]_{\rm gr}&=i\hbar c^\mu,\qquad
 [\widehat\Omega,b_\mu]_{\rm gr}=i\hbar P_\mu,\notag\\
 [\widehat\Omega,P_\mu]_{\rm gr}&=[\widehat\Omega,c^\mu]_{\rm gr}=[\widehat\Omega,z]_{\rm gr}=0.
\end{align}
In Weyl symbols its commutator is exactly first order
\begin{equation}
 \mathsf d=c^\mu\partial_{q^\mu}+P_\mu\partial_{b_\mu}.\label{dquant}
\end{equation}
The equality from equation \eqref{dquant} holds exactly due to the quadratic nature of the charge: the graded Moyal commutator contains only odd differential orders, and derivatives of order at least three of the charge vanish.

The physical observables in the formal constrained system are the degree-zero classes of the BFV differential. For the quantum BFV algebra $\mathcal B_N=C^\infty(W,\mathbb C)\otimes\bigwedge(c,b)[[\hbar]]$, with the product and differential just specified, we find
\begin{equation}
 H^r(\mathcal B_N,\mathsf d)=\begin{cases}
 (C^\infty(\Gamma,\mathbb C)[[\hbar]],\star_{\rm can}),&r=0,\\
 0,&r\ne0.
 \end{cases}\label{qcoh}
\end{equation}
Here $\star_{\rm can}$ is the canonical Moyal product in $z$. The isomorphism is compatible with the classical limit and with the addition or removal of internal vertices in these adapted quantizations.

The calculation separates the elimination of the moment constraints from the elimination of the internal gauge variables. First use the Koszul contraction for $\mathsf d_K=P_\mu\partial_{b_\mu}$, scaling $(P,b)$ to zero. Define
\begin{align}
 h_K&=b_\mu\partial_{P_\mu},&
 \{\mathsf d_K,h_K\}_+&=P_\mu\partial_{P_\mu}+b_\mu\partial_{b_\mu},&
 \{\mathsf d_v,h_K\}_+&=0,\notag\\
 H_K F&=\int_0^1\frac{dt}{t}\,r_t^*h_KF,&
 r_t(z,q,P,c,b)&=(z,q,tP,c,tb).
\end{align}
Here $\{\,,\,\}_+$ is the anticommutator of odd operators and $\mathsf d_v=c^\mu\partial_{q^\mu}$. The integrand is smooth at $t=0$ after dividing by $t$, since $h_KF$ vanishes there. Differentiating $r_t^*F$ with respect to $t$ and integrating gives
\begin{equation}
 \mathsf dH_K+H_K\mathsf d=1-i_Kp_K,\qquad p_KF=F|_{P=b=0},
 \label{eq:koszul-homotopy}
\end{equation}
with $i_K$ the inclusion of the remaining variables. This is a deformation retract onto vertical forms in $q,c$. For each fixed $z$, the allowed $q$-domain is a product of convex half-spaces and is contracted to $q=0$ by $q\mapsto t q$. Indeed $y+t x\cdot Cv_j=(1-t)y+t(y+x\cdot Cv_j)>0$. On the remaining variables put $h_v=q^\mu\partial_{c^\mu}$, $s_t(z,q,c)=(z,tq,tc)$ and $H_vF=\int_0^1(dt/t)s_t^*h_vF$. Then $\{\mathsf d_v,h_v\}_+=q^\mu\partial_{q^\mu}+c^\mu\partial_{c^\mu}$ and
\begin{equation}
 \mathsf d_vH_v+H_v\mathsf d_v=1-i_vp_v,\qquad p_vF=F|_{q=c=0}.
 \label{eq:vertical-homotopy}
\end{equation}
This gives a second deformation retract, now onto functions of $z$. Both homotopies act coefficientwise in $\hbar$ and are smooth in the base parameters. Inclusion of functions independent of $(q,P,c,b)$ is a star-algebra map, because the canonical product separates the external and internal coordinates. This proves the algebra statement and the vanishing at other degrees. Every subdivision has the same total holonomy and the same external-symbol representatives. In particular, for any closed $F$ a representative of its class is the function $F_0(z)=F(z,0,0,0,0)$ included into $\mathcal B_N$. More explicitly, writing $I_N=i_Ki_v$ and $p_N=p_vp_K$, the identities above give
\begin{equation}
 1-I_Np_N=\mathsf d\,(H_K+i_KH_vp_K)+(H_K+i_KH_vp_K)\mathsf d.
\end{equation}
For a subdivision with $M$ links the comparison on cohomology is $[F]\mapsto[I_Mp_NF]$. It is multiplicative on cohomology, since $I_N$ and $I_M$ are star-algebra inclusions, and these comparison maps compose because $p_NI_N=1$. The evaluation $p_N$ itself is not claimed to be a star homomorphism on arbitrary cochains. 

The comparison maps express independence of the placement and number of internal vertices at the level of formal observable cohomology. They do not establish gluing of continuum amplitudes. However, the result is global on $\Gamma$ and includes singular target values. Regularity belongs to the internal cotangent constraint, rather than to the rank of $\Pi$, and it uses formal differential symbols rather than an $L^2$ invariant-state projection. For the unrestricted holonomy configuration space, the corresponding normalized state differential in the adapted coordinate polarization is the de Rham differential in $q$ (with ghost $c$ representing $dq$). Its cohomology on smooth states is concentrated in degree zero. Momentum positivity is not imposed as a spectral condition in that state realization. Equation \eqref{qcoh} instead treats the positive restriction directly in the formal observable complex. This separation avoids interpreting the result as nonperturbative Hilbert-space reduction.

A finite-dimensional count makes the difference between target rank and constraint regularity explicit. With $N$ affine links the unreduced cotangent space has dimension $2N(d+1)$. The adapted $m=(N-1)(d+1)$ independent first-class constraints and their gauge orbits remove $2m$ dimensions. The remaining dimension is $2(d+1)$, independently of $N$ and of the rank of $\Pi$ at the endpoint scalar values. The homotopies above implement the corresponding elimination of the internal canonical pairs and ghost variables in the chosen formal quantum complex. Thus the cohomology calculation is more than a count of classical degrees of freedom, but is not a construction of a physical state space.

\section{Quantum source, target maps and the modular lift}\label{sec:modularlift}

Consider the reduced canonical product and write 
\begin{equation}
Y_+=p_a, \qquad X_+=e^{-aC^T}p, \qquad Y_-=p_a-(Cv)\cdot p, 
\qquad X_-=p. 
\label{eq:quantum_source-1}
\end{equation}
The signs $+$ and $-$ refer to the target and source. The following identities are exact in canonical Weyl symbols
\begin{equation}
 [Y_\pm,f(X_\pm)]_{\star_{\rm can}}=\pm i\hbar (Ef)(X_\pm),\qquad [X_\pm^i,X_\pm^j]_{\star_{\rm can}}=0.\label{mom}
\end{equation}
All cross commutators between the two sets vanish. For the source, $Y_-$ is quadratic, so its commutator with any symbol is exactly its Poisson derivation, while for the target, $Y_+$ is linear and the $X_+$ depend only on mutually commuting coordinates $a,p$. These facts also establish cross commutation with arbitrary smooth functions of the $X_\pm$.

Consider a polynomial in $y$ with smooth $x$ coefficients and define the Weyl-ordered maps by the generating formula
\begin{equation}
 \mathcal Q_\pm(e^{u y}f(x))=e_{\star_{\rm can}}^{uY_\pm/2}\star_{\rm can} f(X_\pm)\star_{\rm can}e_{\star_{\rm can}}^{uY_\pm/2},\label{maps}
\end{equation}
where $u$ is a formal generating variable, independent of $\hbar$. Equation \eqref{mom} gives $e_{\star_{\rm can}}^{uY_\pm}\star_{\rm can} f(X_\pm)\star_{\rm can}e_{\star_{\rm can}}^{-uY_\pm}=(e^{\pm i\hbar uE}f)(X_\pm)$. Moving the two middle exponentials in the product of ordered symbols gives
\begin{align}
 &\mathcal Q_\pm(e^{uy}f)\star_{\rm can}\mathcal Q_\pm(e^{wy}g)\notag\\
 &\qquad=\mathcal Q_\pm\!\left(e^{(u+w)y}
 (e^{\mp\lambda wE}f)(e^{\pm\lambda uE}g)\right).
 \label{eq:zero-map-product}
\end{align}
The twist from equation \eqref{twist} gives the expression in parentheses for the target sign. The source sign is obtained by reversing the factors. 

The extension of the maps $\mathcal Q_\pm$ to arbitrary
smooth functions on $U$ can be formulated in terms of
finite-order differential jets (see \cite{KMSjets}
for the general geometrical construction). Let $z=(y,x)$ be a point of $U$ and let $\beta=(\beta_1,\ldots,\beta_d)$ be a multi-index, with $|\beta|=\sum_{i=1}^d\beta_i$ and
$\partial_x^\beta=\partial_{x_1}^{\beta_1}\cdots
\partial_{x_d}^{\beta_d}$. The differential jet of order $N$ of a function $F\in C^\infty(U)$ at $z$ is the collection
\begin{equation}
 j_z^N F=
 \left\{
 (\partial_y^k\partial_x^\beta F)(z)
 \,:\, k+|\beta|\leq N
 \right\}.
 \label{eq:differential-jet}
\end{equation}
Two smooth functions have the same jet of order $N$ at $z$ if their partial derivatives up to that order coincide at $z$.

In the present construction, write the quantum maps as formal power series
\begin{equation}
 \mathcal Q_\pm(F)
 =\sum_{n=0}^{\infty}\hbar^n\mathcal Q_{\pm,n}(F).
\end{equation}
At each order $n$, the coefficient $\mathcal Q_{\pm,n}(F)$ depends on a finite number of derivatives of $F$ evaluated at the corresponding
classical endpoint $(Y_\pm,X_\pm)$. Thus, it has the form
\begin{equation}
 \mathcal Q_{\pm,n}(F)
 =
 \sum_{k+|\beta|\leq N_n}
 A_{\pm,n}^{k\beta}
 (\partial_y^k\partial_x^\beta F)(Y_\pm,X_\pm),
 \label{eq:quantum-map-jets}
\end{equation}
where $N_n$ is finite and $A_{\pm,n}^{k\beta}$ are smooth functions on the reduced symplectic groupoid, determined by the canonical Weyl product and the ordering prescribed in equation \eqref{maps}.
The leading term is $\mathcal Q_{\pm,0}(F)=F(Y_\pm,X_\pm)$.

The connection between the differential jets and the generating formula \eqref{maps} follows from the identity
\begin{equation}
 \partial_y^k\partial_x^\beta
 \left(e^{uy}f(x)\right)
 =u^k e^{uy}\partial_x^\beta f(x).
 \label{eq:generating-function-jets}
\end{equation}
Consequently, the coefficients of the powers of the formal parameter $u$ in equation \eqref{maps}, after factoring out $e^{uY_\pm}$, determine the differential operators entering equation \eqref{eq:quantum-map-jets}. This construction involves only finite differential
jets at each order in $\hbar$ and does not require the convergence of the Taylor series of $F$.

To see that the maps extend as formal differential maps to all smooth functions on $U$, consider the formal star exponential $K(t)=e_{\star_{\rm can}}^{tY_\pm}$ that satisfies 
\begin{equation}
\partial_t K=Y_\pm\star_{\rm can}K, \qquad K(0)=1.
\label{eq:K-star-exp}
\end{equation}
Write $K=e^{tY_\pm}\sum_{n\ge0}\hbar^n k_n(t)$ with $k_0=1$. If $B_j$ denotes the order-$j$ bidifferential operator of the canonical product, then
\begin{equation}
 \partial_t k_n= e^{-tY_\pm}\sum_{j=1}^n B_j(Y_\pm,e^{tY_\pm}k_{n-j}),\qquad k_n(0)=0\quad(n>0).
 \label{eq:jet-recurrence}
\end{equation}
At each order the right hand side is a polynomial in $t$ with smooth coefficients, by induction and the finite order of $B_j$. Multiplying the exponentials and $f(X_\pm)$ in equation \eqref{maps} therefore gives, at each order, $e^{uY_\pm}$ times a polynomial in $u$ whose coefficients are finite jets of $f$ at $X_\pm$. Replace $u^k e^{uY_\pm}\partial_x^\beta f(X_\pm)$ by $(\partial_y^k\partial_x^\beta F)(Y_\pm,X_\pm)$ to define the extension. Identities of differential maps verified on the generating functions hold for all smooth symbols, because their finite jets can be realized by polynomials at each point. No analyticity in $y$ is assumed. Their leading terms are $\mathsf t^*$ and $\mathsf s^*$. In particular, the target map is the ordinary pullback for the product from equation \eqref{twist}. To see this explicitly, put $A_f(a,p)=f(e^{-aC^T}p)$ and $t=u/2$, where $u$ is the generating parameter. Since $Y_+=p_a$ is linear and $A_f$ is independent of $v,p_a$, the canonical Moyal product gives
\begin{align*}
 e_{\star_{\rm can}}^{tp_a}&=e^{tp_a},\\
 e^{tp_a}\star_{\rm can} A_f&=e^{tp_a}e^{-\lambda t\partial_a}A_f,\\
 (e^{tp_a}e^{-\lambda t\partial_a}A_f)\star_{\rm can} e^{tp_a}
 &=e^{2tp_a}e^{\lambda t\partial_a}e^{-\lambda t\partial_a}A_f
 =e^{2tp_a}A_f.
\end{align*}
Here $\lambda=i\hbar/2$ and the shifts are formal differential series. Thus $\mathcal Q_+(e^{uy}f)=e^{uY_+}f(X_+)$, and the finite-jet extension gives $\mathcal Q_+=\mathsf t^*$ exactly for this choice of symbols and product. However, source ordering corrections can occur at higher powers of $y$. For example, direct canonical Moyal multiplication gives
\begin{equation}
 \mathcal Q_-(y^2)=Y_-\star_{\rm can}Y_-=Y_-^2+\frac{\hbar^2}{4}\operatorname{tr}(C^2),
 \label{eq:source-ordering-correction}
\end{equation}
where only the mixed derivatives of the quadratic symbol $Y_-$ contribute. The signs of the second-order Moyal term and of the mixed contraction are both negative. Thus $\mathcal Q_+$ is an injective homomorphism, $\mathcal Q_-$ an injective antihomomorphism, and their images commute. On weight-one functions the symmetric ordering gives the uncorrected symbols
\begin{equation}
J_f^\pm=\tfrac12(Y_\pm\star_{\rm can} f(X_\pm)+f(X_\pm)\star_{\rm can}Y_\pm)=Y_\pm f(X_\pm). 
\label{eq:uncorrected-symb}
\end{equation}
For $Y_-$, the only possible even correction would contain two derivatives in $v$ of $Y_-$ and hence vanishes. For $Y_+$, linearity is sufficient. From equation \eqref{jcomm} and the homomorphism properties, one obtains
\begin{align}
 [J_f^+,J_g^+]_{\star_{\rm can}}&=i\hbar J_{\{f,g\}_J}^+,&
 [J_f^-,J_g^-]_{\star_{\rm can}}&=-i\hbar J_{\{f,g\}_J}^-,&
 [J_f^+,J_g^-]_{\star_{\rm can}}&=0.\label{endpoints}
\end{align}
Relations \eqref{qcoh} and \eqref{endpoints} place the nonconstant Jacobi Lie algebra in an quantum BFV observable cohomology. 

For the one-dimensional case $d=1$, the matrix $C$ reduces
to a real scalar. Setting $C=1$, such that the Jacobi vector
field is $R=x\partial_x$, the choice $f=x^m$ and $g=x^n$,
with $m,n\in\mathbb{N}_0$, gives
$\{f,g\}_J=(n-m)x^{m+n}$, displaying an exact non-Abelian
polynomial sector. The algebra is not restricted to the regular leaves.

The modular symmetry of the target has a different realization when the interval holonomy is retained. The modular automorphism \eqref{twistedtrace}, outer on the target when $\tau\ne0$, is simultaneously implemented on the two endpoint images in the reduced quantum BFV algebra by the invertible symbol $L=e^{-\tau a}$:
\begin{equation}
 L\star_{\rm can}\mathcal Q_\pm(F)\star_{\rm can} L^{-1}=\mathcal Q_\pm(\sigma F).\label{inner}
\end{equation}
The function $a$ is additive under groupoid multiplication. The sign of the intrinsic twisted trace for the opposite source algebra is reversed. Equation \eqref{inner} implements the same target automorphism on both images, not the two orientation-dependent traces simultaneously.

This follows directly from the conjugation action of the holonomy coordinate. The canonical commutator gives $[a,Y_\pm]=i\hbar$ and $[a,f(X_\pm)]=0$. Since $a$ is linear, conjugation by $e^{-\tau a}$ shifts $Y_\pm$ by $-i\hbar\tau$ and leaves $X_\pm$ fixed. Apply formula \eqref{maps} and extend coefficientwise. The group law adds the $a$ coordinate, so $L$ is a multiplicative function on composable arrows. It has a star inverse $e^{\tau a}$ because both depend only on $a$.

The relation to the group modular character is direct: for left and right translations by $(a_0,b_0)$ in $(a,b)$, the Jacobian determinants are $e^{\tau a_0}$ and $1$, respectively. Thus the left and right Haar densities in $(a,b)$ are $e^{-\tau a}da\,d^db$ and $da\,d^db$, respectively. Since their ratio is $e^{\tau a}$, we use its inverse as $L$ rather than a convention-dependent normalized Poisson modular function. The same $\tau$ enters the residual obstruction equation \eqref{resan} and the modular generator from equation \eqref{mod}. For comparison with operator quantization, on the full group with coordinate half-densities $|da\,d^dv|^{1/2}$ the source and target linear generators are the operators
\begin{align}
 \widehat Y_+&=-i\hbar\partial_a,&\widehat X_+&=-i\hbar e^{-aC^T}\partial_v,\nonumber\\
 \widehat Y_-&=-i\hbar\left(\partial_a-(Cv)\cdot\partial_v-\tfrac12\tau\right),&\widehat X_-&=-i\hbar\partial_v.\label{operators}
\end{align}
The $-\tau/2$ term is the half-divergence of the left-invariant dilation field. The multiplication operator $L$ implements the same shift. Indeed, for a real vector field $V$, Weyl quantization of the linear symbol $V^i p_i$ on coordinate half-densities is $-i\hbar(V^i\partial_i+\partial_i V^i/2)$. For $V=\partial_a-(Cv)\cdot\partial_v$ its divergence is $-\tau$. The operators are formally symmetric on $C_c^\infty(G)$, and
\begin{equation}
 \widehat L\widehat Y_\pm\widehat L^{-1}=\widehat Y_\pm-i\hbar\tau,\qquad
 \widehat L\widehat X_\pm\widehat L^{-1}=\widehat X_\pm.
\end{equation}
This is a similarity by multiplication, not unitary conjugation. The modular automorphism is not a $*$-automorphism for real $\hbar$ and complex conjugation as involution when $\tau\ne0$. These identities hold on the indicated domain and do not impose $\widehat Y_\pm>0$ spectrally. 

In this sense the holonomy degree of freedom supplies a realization of a symmetry that the endpoint algebra by itself cannot implement by conjugation. In particular, the central value of $y$ on the singular quotient is shifted formally by $-i\hbar\tau$; the quotient has no element generating that shift by a commutator. The groupoid still has the canonical conjugate $a$, for which $[a,Y_\pm]=i\hbar$. The inner implementation should not be interpreted as cancellation of the residual anomaly by a physical boundary state. Moreover, $L$ is not a unitary time-evolution operator: the real exponential gives an imaginary shift of the Weyl symbol. Its use here is algebraic, and the relation does not supply a positive representation or a dynamical Hamiltonian.

\section{A nonzero linear Jacobi bivector}\label{sec:nonzero}

In this section, we consider an example of nonzero linear Jacobi bivector as representing a singular modular class and deformed Jacobi sector.

The smallest possible target dimension with a nonzero bivector is two. We choose the following linear pair on $M=\mathbb R^2_{u,v}$
\begin{equation}
 \pi=u\partial_u\wedge\partial_v,\qquad R=u\partial_u.\label{newpair}
\end{equation}
Both tensors vanish on $u=0$, but neither vanishes identically. In two dimensions the trivector Jacobi identity is automatic, and $\mathcal L_R\pi=0$ since $R(u)=u$ and $[R,\partial_u]=-\partial_u$. The bracket is
\begin{equation}
 \{f,g\}_J=u(f_u g_v-f_v g_u+f g_u-g f_u).
\end{equation}
This is not the zero-bivector model in different base coordinates: bivector rank is invariant under base diffeomorphisms. For comparison, the direct JSM action in the sign convention $\pi(df,dg)+fR(g)-gR(f)$ is
\begin{equation}
 S_J=\int_\Sigma(\eta_u\wedge du+\eta_v\wedge dv+u\eta_u\wedge(\eta_v-\lambda_J)),
\end{equation}
where $\eta_u,\eta_v$ are auxiliary one-forms and $\lambda_J$ is the additional JSM one-form, distinct from the deformation parameter $\lambda=i\hbar/2$. Variation with respect to $\eta_u,\eta_v,\lambda_J,u,v$, respectively, gives
\begin{align}
 du+u(\eta_v-\lambda_J)&=0,&dv-u\eta_u&=0,&u\eta_u&=0,\notag\\
 d\eta_u+\eta_u\wedge(\eta_v-\lambda_J)&=0,&d\eta_v&=0.
 \label{eq:direct-jsm-variation}
\end{align}
In particular $dv=0$ follows from the second and third equations, whereas in the poissonized model the corresponding equation is $dw=0$. In particular the direct and enlarged constrained systems must not be identified without a separate reduction argument.

\subsection{Poissonization, classical action and modular cohomology}

In positive poissonization coordinates the tensor and Euler field are
\begin{equation}
 \Pi=u(\partial_y-y^{-1}\partial_v)\wedge\partial_u,
 \qquad
 Z=y\partial_y.\label{newpi}
\end{equation}
Introduce the global coordinate $w=v+\log y$. Here, the coordinates are dimensionless, otherwise use $\log(y/y_*)$. Then $D=\partial_y|_w=\partial_y|_v-y^{-1}\partial_v$, $E=u\partial_u$, and
\begin{equation}
 \Pi=D\wedge E,\quad Z=yD+\partial_w,\quad [D,E]=0,\quad [Z,D]=-D,\quad [Z,E]=0.\label{newstraight}
\end{equation}
The poissonized target is therefore the positive affine dual times a central line, but the Euler action is not the one in Section~\ref{sec:geom}. This distinction is essential for the Jacobi sector. To compare Poisson manifolds of equal dimension, add an inert central coordinate $w$ to the zero-bivector affine example. On its Poisson center $C^\infty(\mathbb R_w)$ the original Euler field $y\partial_y$ acts trivially. In the present model $Zw=1$. A homogeneous Poisson diffeomorphism would intertwine the Euler fields and induce an isomorphism of their Poisson centers, which is impossible since one action is zero and the other is not. This proves inequivalence of the two specified homogeneous Poisson structures of equal dimension, not a general obstruction to homogeneous Poisson equivalences or inequivalence of every possible quantum deformation. In the new coordinates the PSM is BF for $\mathfrak g=\langle H,T,W\rangle$ with $[H,T]=T$ and $W$ central. Explicitly, with $A_y,A_u,A_w$ the transformed one-forms, its action is
\begin{equation}
 S=\int_\Sigma(A_y\wedge dy+A_u\wedge du+A_w\wedge dw+u A_y\wedge A_u).
\end{equation}
The original covector components $\eta_y,\eta_u,\eta_v$ satisfy 
\begin{equation}
A_y=\eta_y-\eta_v/y, \qquad A_u=\eta_u, \qquad A_w=\eta_v. 
\label{eq:A-eqs}
\end{equation}
Variation gives the equations 
\begin{align}
dy+u A_u&=0, 
\nonumber
\\
du-u A_y&=0, 
\nonumber
\\
dw&=0,
\nonumber
\\
dA_y&=0,
\nonumber
\\
dA_u+A_y\wedge A_u&=0,
\nonumber
\\
dA_w&=0.
\label{eq:A-eqs-motion}
\end{align} 
The BF gauge algebra, BRST differential and BV cotangent lift are obtained from relations \eqref{eq:BF-gauge-algebra}, \eqref{eq:BF-BRST-differential} and 
\eqref{eq:BF-BV-cotangent-lift}, respectively, by replacing $\mathfrak{g}_C$ with 
$\mathfrak{aff}(\mathbb{R})\oplus\mathbb{R}W$. Since $W$ is central, the additional components satisfy
\begin{equation}
 sA^W=dc^W,\qquad sc^W=0,\qquad sw=0.
\end{equation}
The central sector therefore introduces no additional interaction terms in the residual BV Hamiltonian and does not contribute to the modular character.

The coordinate transformation has unit Jacobian. For $\rho=dy\,du\,dv=dy\,du\,dw$, the only nonzero components of $\partial_I\Pi^{IJ}$ in the original coordinates are
\begin{equation}
 \partial_u\Pi^{uy}=-1,\qquad \partial_u\Pi^{uv}=y^{-1}.
\end{equation}
Thus the vector field
\begin{equation}
 X_\rho=-\partial_y+y^{-1}\partial_v=-D \label{newmod}
\end{equation}
is nonzero at every point of the zero-rank hypersurface $u=0$, proving that the modular class is nontrivial. For $u\ne0$ it equals $\{\log|u|,\cdot\}$. In the straightened coordinates the Poisson differential does not differentiate $w$ and splits into the affine complex and its copy wedged with $\partial_w$. More precisely, every multivector $V$ has a unique splitting $V=V_0+V_1\wedge\partial_w$ with affine multivectors $V_0,V_1$ depending smoothly on $w$. Since $[\Pi,\partial_w]_{\rm S}=0$ and $\Pi$ has no $w$ derivatives, one has
\begin{equation}
[\Pi,V]_{\rm S}=[\Pi,V_0]_{\rm S}+[\Pi,V_1]_{\rm S}\wedge\partial_w.
\label{eq:P-V-S}
\end{equation}
The smooth divisions and integrations used in relations \eqref{cohom} are smooth in the parameter $w$ (one can choose the same base point $(1,0)$ for the primitive at every $w$). Thus the two summands are computed by the affine cohomology with smooth parameter dependence, and it follows that
\begin{align}
 H^0_\Pi&=C^\infty(\mathbb R_w), & H^1_\Pi&=C^\infty(\mathbb R_w)[D]\oplus C^\infty(\mathbb R_w)[\partial_w],\notag\\
 H^2_\Pi&=C^\infty(\mathbb R_w)[D\wedge\partial_w], & H^3_\Pi&=0.
\end{align}
In particular the Casimir $w$ is not a function of the original Jacobi base alone. The same construction exhibits the difference between the underlying Poisson structure and the Jacobi data without requiring an intrinsically nonlinear Poisson normal form. The regular leaves are the half-planes $w=\mathrm{const}$, $u>0$ or $u<0$ and points with $u=0$ are zero-dimensional leaves.

The equations of motion in \eqref{eq:A-eqs-motion} also show how the extra Jacobi structure enters the classical field theory. On a connected worldsheet the Casimir $w$ is constant, and hence $dv=-dy/y$ along a solution. On $u\ne0$ the first two equations imply $A_y=du/u$ and $A_u=-dy/u$; these satisfy the two affine curvature equations by direct substitution. At $u=0$ they instead impose $dy=du=0$ on a solution lying on the rank-zero locus, leaving a flat connection with its global holonomy data. The field $A_w$ is closed and its periods may survive on a non-simply-connected source. The central sector has no local propagating mode, but the relation $w=v+\log y$ ties the original Jacobi coordinate $v$ to the positive scalar $y$. It is this mixing that changes the homogeneous boundary observables despite the local BF equations in straightened coordinates having the affine form.

\subsection{Residual BV obstruction and interval BFV reduction}

The Lie algebra modular character is $\vartheta(H)=1$, $\vartheta(T)=\vartheta(W)=0$. For the absolute connection ring the residual action in straightened BF coordinates obeys
\begin{equation}
 \Delta S_K=\chi(\Sigma)c^H,\quad Qc^H=Qc^W=0,\quad Qc^T=-c^Hc^T.
\end{equation}
In the ordered basis $(H,T,W)$ the adjoint matrix of $c$ is
\begin{equation}
 \operatorname{ad}_c=\begin{pmatrix}0&0&0\\-c^T&c^H&0\\0&0&0\end{pmatrix}.
\end{equation}
The central component has zero adjoint trace and cannot change the supertrace. At any $B_0=(y_0,0,w_0)$ the coadjoint action fixes $B_0$, so restriction to the constant ghosts is a cochain map. The nonzero character $c^H$ is not a coboundary in their Chevalley--Eilenberg complex. This proves the same obstruction for closed and fixed-$B$ sources with $\chi\ne0$. The fixed-$A$ relative complex has no constant ghost and no such term. On a regular component in the closed-source residual complex the scalar zero-mode obeys 
\begin{equation}
(S_K,u)=c^H u, 
\label{eq:SK_master}
\end{equation}
so the counterterm $C=i\hbar\chi(\Sigma)\log|u|$ satisfies 
\begin{equation}
(S_K,C)=i\hbar\chi(\Sigma)c^H, \qquad (C,C)=\Delta C=0.
\label{eq:SK-C-counter-term}
\end{equation}
Thus $S_K+C$ solves the residual QME exactly in the flat straightened BV measure. Note that these affirmations refer to this specified residual model, and they should not be automatically generalized to a nonlinear change of variables in an unspecified renormalized continuum measure.

The group is $G=(\mathbb R\ltimes\mathbb R)\times\mathbb R$. In cotangent coordinates $(a,b,r;p_a,p_b,p_r)$, with $b$ the adapted translation coordinate of Section~\ref{sec:reduction} and $r$ central, the moment maps are
\begin{equation}
 \mathsf s=(p_a-bp_b,p_b,p_r), \qquad \mathsf t=(p_a,e^{-a}p_b,p_r).
\end{equation}
The original Jacobi coordinate is recovered at either endpoint by $v=w-\log y$. If we restrict the relations above to $p_a>0$, $p_a-bp_b>0$, and for fixed source $(y,u,w)$, the allowed arrows satisfy $y+bu>0$, with $a,r$ unrestricted. These fibers are convex and hence simply connected. The interval reduction is this open cotangent groupoid. On $N$ links, the total holonomy and internal prefixes give a canonical cotangent chart with $3(N-1)$ internal coordinates $q$ and momenta $P$. On the adapted open extension, the positivity conditions are $y+u b_j>0$ for each prefix. The Weyl ghost charge $-c^\mu P_\mu$ has exact differential $c^\mu\partial_{q^\mu}+P_\mu\partial_{b^{\rm gh}_\mu}$. Here, the superscript distinguishes ghost momenta from translation coordinates. The central matching condition is equality of the $p_r$ components at adjacent vertices, and the central internal translation contributes one ordinary Koszul--de Rham pair. With $q=(a_j,b_j,r_j)_{j<N}$, the homotopies in relations \eqref{eq:koszul-homotopy} and \eqref{eq:vertical-homotopy} act on $3(N-1)$ pairs. The second one is defined globally since
\begin{equation}
 y+tub_j=(1-t)y+t(y+ub_j)>0,\quad 0\le t\le1.
\end{equation}
Writing $\Gamma'=\{p_a>0,\ p_a-bp_b>0\}\subset T^*G$, we obtain
\begin{equation}
 H^k(\mathcal B'_N,\mathsf d)=\begin{cases}
 (C^\infty(\Gamma',\mathbb C)[[\hbar]],\star_{\rm can}),& k=0,\\
 0,& k\ne0.
 \end{cases}
\end{equation} The same representatives in total holonomy coordinates establish subdivision compatibility. No assumption on the rank at $u=0$ enters this discussion.

\subsection{Star product, modular lift and the failure of undeformed closure}

Substituting the commuting derivations defined in equation \eqref{newstraight} into the twist formula \eqref{twist}, we obtain the star product
\begin{align}
 F\star G
 &=
 \sum_{n=0}^{\infty}
 \frac{1}{n!}\left(\frac{i\hbar}{2}\right)^n
 \sum_{k=0}^{n}(-1)^k\binom{n}{k}
 \left(D^{n-k}E^kF\right)
 \left(E^{n-k}D^kG\right),
 \label{eq:new-star-product}
\end{align}
where $D=\partial_y|_w$ and $E=u\partial_u$. Since $[D,E]=0$, the bidifferential operators
\begin{equation}
 \mathcal P_{ij}=D_iE_j-E_iD_j,
 \qquad i,j=1,2,3,
\end{equation}
acting on different factors of a triple tensor product commute pairwise. Consequently,
\begin{align}
 (F\star G)\star H
 &=F\star(G\star H)
 \nonumber\\
 &=m^{(3)}
 \exp\left[
 \frac{i\hbar}{2}
 \left(\mathcal P_{12}+\mathcal P_{13}
 +\mathcal P_{23}\right)
 \right](F\otimes G\otimes H),
 \label{eq:new-star-associativity}
\end{align}
where $m^{(3)}$ denotes ordinary multiplication of the three factors.

The compatibility of this product with the homogeneous structure follows from
\begin{equation}
 [Z,D]=-D,\qquad [Z,E]=0,\qquad
 Z=yD+\partial_w.
\end{equation}
In fact, introducing the total grading operator $\mathcal Z=Z+\hbar\partial_\hbar$, one obtains
\begin{equation}
 \left[
 Z_1+Z_2+\hbar\partial_\hbar,\,
 \hbar(D_1E_2-E_1D_2)
 \right]=0.
\end{equation}
It follows that
\begin{equation}
 \mathcal Z(F\star G)
 =(\mathcal ZF)\star G
 +F\star(\mathcal ZG).
 \label{eq:new-star-grading}
\end{equation}
Moreover, since $Dw=Ew=0$, the additional coordinate $w$ remains central in the quantum algebra:
\begin{equation}
 w\star F=F\star w=wF,\qquad
 [w,F]_\star=0.
 \label{eq:new-central-element}
\end{equation}

Let us now examine the modular properties of the product from equation \eqref{eq:new-star-product}. With respect to the flat density $\rho=dy\,du\,dw$, the formal transposes of
the differential operators are
\begin{equation}
 D^t=-D,\qquad E^t=-E-1.
\end{equation}
For compactly supported coefficients of $F$ and $G$, integration by parts gives
\begin{align}
 T(F\star G)
 &=\int_U F
 \exp\left(\frac{i\hbar}{2}D\right)G\,\rho,
 \nonumber\\
 T(G\star F)
 &=\int_U F
 \exp\left(-\frac{i\hbar}{2}D\right)G\,\rho,
 \label{eq:new-modular-integrals}
\end{align}
where $T(F)=\int_U F\rho$. Thus, the twisted trace property takes the form
\begin{equation}
 T(F\star G)=T(G\star\sigma F),\qquad
 \sigma=\exp(-i\hbar D).
 \label{eq:new-twisted-trace}
\end{equation}

To establish the outerness of $\sigma$, consider the restriction map
\begin{equation}
 \mathcal R_0(F)=F(y,0,w).
\end{equation}
Since $(E^kF)|_{u=0}=0$ for every $k\geq1$, equation \eqref{eq:new-star-product} implies that
\begin{equation}
 \mathcal R_0(F\star G)
 =\mathcal R_0(F)\mathcal R_0(G).
\end{equation}
The quotient algebra by $\ker\mathcal R_0$ is therefore commutative. Nevertheless,
\begin{equation}
 \sigma(y)=y-i\hbar,\qquad
 \sigma(u)=u,\qquad
 \sigma(w)=w.
 \label{eq:new-modular-action}
\end{equation}
Since any inner automorphism induces the identity on this commutative quotient, the modular automorphism $\sigma$ is outer.

The absence of a smooth strictly positive cyclic density can also be established directly. Indeed, cyclicity at first order in $\hbar$ requires a leading density
$\rho'=h(y,u,w)\rho$ satisfying
\begin{equation}
 \partial_I(h\Pi^{IJ})=0.
\end{equation}
For the bivector from equation \eqref{newstraight}, these equations reduce to
\begin{equation}
 \partial_u(uh)=0,\qquad
 u\partial_y h=0.
 \label{eq:new-cyclic-density}
\end{equation}
Evaluating the first equation at $u=0$ gives $h(y,0,w)=0$, contradicting strict positivity. On each regular component $u\neq0$, however, the positive solutions are
\begin{equation}
 h(y,u,w)=\frac{h_\pm(w)}{|u|},
 \qquad h_\pm(w)>0,
\end{equation}
where the signs distinguish the two regular components. These densities are necessarily singular at $u=0$, in agreement with the nontrivial modular class
established in equation \eqref{newmod}.

We next construct the quantum source and target maps on the reduced symplectic groupoid. In the canonical cotangent coordinates $(a,b,r;p_a,p_b,p_r)$, introduce
the endpoint symbols
\begin{align}
 Y_+&=p_a,
 &U_+&=e^{-a}p_b,
 &W_+&=p_r,
 \nonumber\\
 Y_-&=p_a-bp_b,
 &U_-&=p_b,
 &W_-&=p_r.
 \label{eq:new-endpoint-symbols}
\end{align}
Here the signs $+$ and $-$ denote the target and source, respectively, while $W_\pm$ represent the additional central component of the Lie algebra.

The canonical Weyl product gives the exact commutation relations
\begin{align}
 [Y_\pm,U_\pm]_{\star_{\rm can}}
 &=\pm i\hbar U_\pm,
 \nonumber\\
 [Y_\pm,W_\pm]_{\star_{\rm can}}
 &=[U_\pm,W_\pm]_{\star_{\rm can}}=0.
 \label{eq:new-endpoint-commutators}
\end{align}
All commutators between opposite endpoint sets vanish
\begin{equation}
 [A_+,B_-]_{\star_{\rm can}}=0,
 \qquad A,B\in\{Y,U,W\}.
 \label{eq:new-cross-commutators}
\end{equation}
More generally, for any smooth function $f(u,w)$, one has
\begin{equation}
 [Y_\pm,f(U_\pm,W_\pm)]_{\star_{\rm can}}
 =\pm i\hbar(Ef)(U_\pm,W_\pm).
 \label{eq:new-endpoint-derivation}
\end{equation}

The quantum endpoint maps are then defined by specializing the generating formula from equation \eqref{maps} to the present model
\begin{align}
 \mathcal Q_\pm(e^{\xi y}f(u,w))
 &=
 e_{\star_{\rm can}}^{\xi Y_\pm/2}
 \star_{\rm can}f(U_\pm,W_\pm)
 \star_{\rm can}
 e_{\star_{\rm can}}^{\xi Y_\pm/2},
 \label{eq:new-quantum-maps}
\end{align}
where $\xi$ is a formal generating parameter. The definition extends to arbitrary formal smooth symbols by differential jets, as in Section~\ref{sec:modularlift}.

In particular, the commutator from equation \eqref{eq:new-endpoint-derivation} implies the conjugation identity
\begin{align}
 &e_{\star_{\rm can}}^{\xi Y_\pm}
 \star_{\rm can}f(U_\pm,W_\pm)
 \star_{\rm can}e_{\star_{\rm can}}^{-\xi Y_\pm}
 \nonumber\\
 &\hspace{2cm}
 =\left(e^{\pm i\hbar\xi E}f\right)(U_\pm,W_\pm).
 \label{eq:new-endpoint-conjugation}
\end{align}
Consequently, setting $\lambda=i\hbar/2$, one finds
\begin{align}
 &\mathcal Q_\pm(e^{\xi y}f)
 \star_{\rm can}\mathcal Q_\pm(e^{\zeta y}g)
 \nonumber\\
 &\qquad=
 \mathcal Q_\pm\left[
 e^{(\xi+\zeta)y}
 \left(e^{\mp\lambda\zeta E}f\right)
 \left(e^{\pm\lambda\xi E}g\right)
 \right].
 \label{eq:new-map-product}
\end{align}
Comparison with the star product from equation \eqref{eq:new-star-product} establishes the homomorphism and antihomomorphism properties
\begin{align}
 \mathcal Q_+(F\star G)
 &=\mathcal Q_+(F)\star_{\rm can}\mathcal Q_+(G),
 \nonumber\\
 \mathcal Q_-(F\star G)
 &=\mathcal Q_-(G)\star_{\rm can}\mathcal Q_-(F),
 \nonumber\\
 [\mathcal Q_+(F),\mathcal Q_-(G)]_{\star_{\rm can}}
 &=0.
 \label{eq:new-map-properties}
\end{align}
Both maps are injective since their classical limits are pullbacks by the surjective source and target maps. The two quantum endpoint algebras thus coexist as commuting subalgebras of the degree-zero quantum BFV cohomology.

Although the modular automorphism from equation \eqref{eq:new-twisted-trace} is outer on the target algebra, it admits an inner realization on the reduced groupoid. Indeed, define
\begin{equation}
 L=e^{-a}.
\end{equation}
Since the coordinate $a$ is additive under groupoid multiplication, $L$ satisfies
\begin{equation}
 L(\gamma_1\gamma_2)=L(\gamma_1)L(\gamma_2)
\end{equation}
for every composable pair of arrows. Moreover,
\begin{equation}
 L\star_{\rm can}L^{-1}
 =L^{-1}\star_{\rm can}L=1,\qquad L^{-1}=e^a.
\end{equation}
Using the exact canonical commutators
\begin{equation}
 [a,Y_\pm]_{\star_{\rm can}}=i\hbar,\qquad
 [a,U_\pm]_{\star_{\rm can}}
 =[a,W_\pm]_{\star_{\rm can}}=0,
\end{equation}
one obtains
\begin{align}
 L\star_{\rm can}Y_\pm\star_{\rm can}L^{-1}
 &=Y_\pm-i\hbar,
 \nonumber\\
 L\star_{\rm can}U_\pm\star_{\rm can}L^{-1}
 &=U_\pm,
 \nonumber\\
 L\star_{\rm can}W_\pm\star_{\rm can}L^{-1}
 &=W_\pm.
 \label{eq:new-inner-generators}
\end{align}
Relations \eqref{eq:new-modular-action}, \eqref{eq:new-quantum-maps} and \eqref{eq:new-inner-generators} therefore imply that
\begin{equation}
 L\star_{\rm can}\mathcal Q_\pm(F)
 \star_{\rm can}L^{-1}
 =\mathcal Q_\pm(\sigma F).
 \label{eq:new-inner-modular-lift}
\end{equation}
Thus, the same target modular automorphism is implemented simultaneously on both endpoint images.

Finally, the Weyl quantization of the symbols from relations \eqref{eq:new-endpoint-symbols} on coordinate half-densities $|da\,db\,dr|^{1/2}$ gives the differential operators
\begin{align}
 \widehat Y_+
 &=-i\hbar\partial_a,
 &
 \widehat U_+
 &=-i\hbar e^{-a}\partial_b,
 \nonumber\\
 \widehat Y_-
 &=-i\hbar\left(
 \partial_a-b\partial_b-\frac12\right),
 &
 \widehat U_-
 &=-i\hbar\partial_b,
 \nonumber\\
 \widehat W_+
 &=\widehat W_-=-i\hbar\partial_r.
 \label{eq:new-half-density-operators}
\end{align}
The term $-1/2$ in $\widehat Y_-$ arises from the half-divergence of the vector field
$\partial_a-b\partial_b$. These operators satisfy the commutation relations
\eqref{eq:new-endpoint-commutators} and \eqref{eq:new-cross-commutators} on the common invariant domain $C_c^\infty(G)$ of coordinate half-densities. The multiplication operator $\widehat L=e^{-a}$ realizes the modular shifts
\begin{equation}
 \widehat L\widehat Y_\pm\widehat L^{-1}
 =\widehat Y_\pm-i\hbar.
\end{equation}
This differential-operator realization is defined on the full group. However, it does not establish a Hilbert-space representation satisfying the spectral positivity conditions $Y_+>0$ and $Y_->0$ associated with the positive poissonization.

In contrast to relation \eqref{jcomm}, a classical homogeneous lift now reads
\begin{equation}
 J_f=y f(u,w-\log y),\qquad D J_f=(1-\partial_v)f,\qquad D^2 J_f=y^{-1}(\partial_v^2-\partial_v)f.
\end{equation}
Thus the proof of exact undeformed closure no longer applies. Writing $\mathcal P=D\otimes E-E\otimes D$ (to distinguish it from the internal momenta), the third-order term is explicitly
\begin{align}
 m\mathcal P^3(F\otimes G)={}&D^3F\,E^3G-3D^2EF\,E^2DG\notag\\
 &+3DE^2F\,ED^2G-E^3F\,D^3G.
\end{align}
The odd part of the product gives
\begin{equation}
 \frac{[J_f,J_g]_\star}{i\hbar}=J_{\{f,g\}_J}-\frac{\hbar^2}{24}m\mathcal P^3(J_f\otimes J_g)+O(\hbar^4).\label{newcorrection}
\end{equation}

As a concrete counterexample, consider $f=e^{2v}$ and $g=u$. Then $J_f=e^{2w}/y$, $J_g=yu$, $EJ_f=0$, $E^kJ_g=yu$ for $k\ge1$, and $D^3J_f=-6e^{2w}/y^4$. The classical bracket is $-u e^{2v}$, but
\begin{equation}
 \frac{[J_f,J_g]_\star}{i\hbar}=-yu e^{2v}+\frac{\hbar^2}{4y}u e^{2v}+O(\hbar^4).
\end{equation}
In this example only the terms with all $D$ derivatives acting on $J_f$ survive, so the individual products are
\begin{equation}
 J_f\star J_g=yu\,e^{\lambda D}J_f=\frac{yu e^{2w}}{y+\lambda},\qquad
 J_g\star J_f=yu\,e^{-\lambda D}J_f=\frac{yu e^{2w}}{y-\lambda}.
\end{equation}
Their difference gives the exact all-order expression
\begin{equation}
 \frac{[J_f,J_g]_\star}{i\hbar}=-\frac{yu e^{2w}}{y^2+\hbar^2/4}
 =-\frac{yu e^{2v}}{1+\hbar^2/(4y^2)},
 \label{eq:all-order-new}
\end{equation}
expanded formally. No convergence or complex shift of arbitrary smooth functions is required. 

It is important to note that this example does not imply a failure of associativity or BFV nilpotency. In particular, since $\mathcal Z\hbar=\hbar$ and $\mathcal ZJ_f=J_f$, equation \eqref{eq:new-star-grading} implies
\begin{equation}
 \mathcal Z\left(\frac{[J_f,J_g]_\star}{i\hbar}\right)
 =\frac{[J_f,J_g]_\star}{i\hbar}.
\end{equation}
The correction has total weight one when $\hbar$ has weight one, so the Rees-graded quantum Lie sector survives. But what is obtained here it is not the original classical Jacobi Lie algebra with the uncorrected lift. The endpoint maps faithfully transport this deformed commutator.

The correction in equation \eqref{eq:all-order-new} is a change of the structure of the endpoint observable algebra, rather than a loop correction to a scattering amplitude. The first correction is proportional to $\hbar^2/y^2$ relative to the classical result. At fixed $y>0$ it disappears in the formal classical limit; the formal expansion does not establish uniform control as $y$ approaches zero. Since $\hbar$ and $y$ have equal homogeneous weight, their ratio is compatible with the scaling of the poissonization. The formula illustrates the sensitivity of quantum boundary symmetry to the homogeneous lift, even in models with the same underlying affine Poisson tensor. No ordering-independent obstruction or experimentally measurable energy scale is inferred from this particular commutator.

\subsection{A contact comparison beyond the affine Poisson normal form}

For contrast, consider 
\begin{equation}
M=\mathbb R^3_{q,p,z}, \qquad R=\partial_z, 
\qquad \pi=(\partial_q+p\partial_z)\wedge\partial_p. 
\label{eq:contact-model}
\end{equation}
The contact form is $dz-p\,dq$ so the poissonization is symplectic. The Jacobi identities in this case can be checked using $[\partial_z,\partial_q+p\partial_z]=[\partial_z,\partial_p]=0$ and $[\partial_q+p\partial_z,\partial_p]=-\partial_z$, or equivalently by checking the Poisson identity in the Darboux coordinates below. Its poissonized tensor in $(y,z,q,p)$ is
\begin{equation}
 \Pi=\partial_y\wedge\partial_z+y^{-1}(\partial_q+p\partial_z)\wedge\partial_p.
\end{equation}
In coordinates $(y,z,q,P=yp)$ the product rule gives $\{q,P\}=y\{q,p\}=1$ and $\{z,P\}=y\{z,p\}+p\{z,y\}=p-p=0$. The only elementary nonzero brackets are $\{y,z\}=\{q,P\}=1$, so the tensor is $\partial_y\wedge\partial_z+\partial_q\wedge\partial_P$ in these coordinates. The Euler field is $y\partial_y+P\partial_P$. The Liouville density is $dy\,dz\,dq\,dP=y\,dy\,dz\,dq\,dp$ and its modular vector vanishes. Let $V=(0,\infty)_y\times\mathbb R^3_{z,q,P}$, $X=(y,z,q,P)$ and $J^{IJ}=\{X^I,X^J\}$. 

Recall that in the constant Poisson coordinates the residual AKSZ interaction is quadratic in the momentum superfield is 
\begin{equation}
S_K=\tfrac12\int_K J^{IJ}\boldsymbol\eta_I\boldsymbol\eta_J,
\label{eq:AKSZ-interaction}
\end{equation}
where $\int_K$ evaluates the source fundamental class and $\boldsymbol\eta$ is the degree-one cotangent superfield. The action $S_K$ independent of the scalar superfield. Consequently 
\begin{equation}
(S_K,S_K)=\Delta S_K=0
\label{eq:SKSK-vanishing}
\end{equation}
in the flat canonical residual measure. Moreover the Moyal bidifferential operator $\mathcal P_J=J^{IJ}\partial_I\otimes\partial_J$ obeys $m\mathcal P_J$ under integration by parts as $-J^{IJ}\partial_I\partial_J=0$. The same cancellation applies at every positive order since all derivatives commute. Thus we get 
\begin{equation}
\int_V F\star G\,d^4X=\int_V FG\,d^4X 
\label{eq:star-equals-normal}
\end{equation}
for compactly supported coefficients. With 
\begin{equation}
[Z,\partial_y]=-\partial_y, \qquad [Z,\partial_P]=-\partial_P,
\label{eq:Z-part}
\end{equation}
while the other coordinate derivatives commute with $Z$, the product is homogeneous for $Z+\hbar\partial_\hbar$. The simply connected positive symplectic target has the pair groupoid with symplectic form $\omega_t-\omega_s$ (with $\omega$ inverse to the Poisson structure in the adopted convention). The groupoid product is the Moyal product with bidifferential operator $\mathcal P_{J,t}-\mathcal P_{J,s}$, so the endpoint pullbacks satisfy
\begin{align}
 \mathsf t^*F\star_{\rm pair}\mathsf t^*G&=\mathsf t^*(F\star G),&
 \mathsf s^*F\star_{\rm pair}\mathsf s^*G&=\mathsf s^*(G\star F),\notag\\
 [\mathsf t^*F,\mathsf s^*G]_{\star_{\rm pair}}&=0.
\end{align}
The cyclic trace gives the trivial modular automorphism in this example. This comparison illustrates that nonzero bivectors can change the Poisson rank and modular mechanism altogether.

The finite-interval formal BFV calculation also has a direct realization for this contact comparison. For $N$ pair-groupoid arrows, write $(t_j,s_j)\in V\times V$. Adjacent endpoints obey $C_j=t_j-s_{j+1}=0$ for $j<N$. Their Poisson brackets vanish because the two adjacent copies have opposite symplectic forms. More explicitly, set $Q_j=(t_j+s_{j+1})/2$ and $P_j^{\rm int}=(J^{-1})^TC_j$. Then
\begin{align}
 \{C_j^I,C_k^L\}&=\delta_{jk}(J^{IL}-J^{IL})=0,&
 \{Q_j^I,Q_k^L\}&=0,\notag\\
 \{Q_j^I,C_k^L\}&=\delta_{jk}J^{IL},&
 \{Q_j^I,(P_k^{\rm int})_L\}&=\delta_{jk}\delta^I_L.
\end{align}
These pairs commute with the external endpoints $(t_N,s_1)$ because they involve disjoint coordinate factors. The superscript distinguishes internal momenta from the Darboux coordinate $P=yp$. On the constraint surface $Q_j\in V$, and one can choose the adapted open extension with unrestricted internal momenta, exactly as in the affine construction. The charge $-c\cdot P^{\rm int}$ gives the same Koszul--de Rham differential, whose vertical part contracts along $Q_j\mapsto X_*+t(Q_j-X_*)$ for any fixed $X_*\in V$. Convexity of $V$ guarantees this homotopy stays in the domain. Thus the degree-zero formal observable cohomology is the Moyal algebra on $V\times V$ with opposite source bracket, and all other degrees vanish. The identity modular implementer is multiplicative. This is a finite-dimensional construction in a specified adapted chart, not continuum sewing.

Even in this symplectic case the uncorrected homogeneous lifts need not preserve the classical Jacobi bracket. For $f=q^3$, $g=p^3$, the lifts are $F=yq^3$, $G=P^3/y^2$. They are independent of $z$, so only the $(q,P)$ part of the Moyal bidifferential operator contributes. The first and third odd terms are $m\mathcal P_J(F\otimes G)=9q^2P^2/y$ and $m\mathcal P_J^3(F\otimes G)=36/y$. The commutator therefore gives exactly
\begin{equation}
 \frac{[F,G]_{\star}}{i\hbar}=9yq^2p^2-\frac{3\hbar^2}{2y}.
\end{equation}
All higher odd terms vanish by the degree in $q,P$. Hence the issue of exact classical Jacobi closure is independent of non-unimodularity in these orderings.

The physical distinction from the affine examples is already visible at the classical level. In Darboux coordinates the constant invertible Poisson tensor allows one to solve the one-form constraint algebraically, $A_I=-(J^{-1})_{IJ}dX^J$. The remaining bulk equations $dA_I=0$ follow identically. Substitution in the PSM action gives the metric-independent functional
\begin{equation}
 S_{\rm PSM}[X,A(X)]=\frac12\int_\Sigma (J^{-1})_{IJ}\,dX^I\wedge dX^J.
 \label{eq:hep-contact-effective-action}
\end{equation}
On the convex Darboux target this two-form is exact, with primitive $\tfrac12 (J^{-1})_{IJ}X^I dX^J$. Thus for smooth maps into this domain the reduced action is a boundary term, vanishing on a closed source. This is a classical statement, before choosing boundary conditions or a quantum measure, and explains the absence of local propagating degrees of freedom. The pair groupoid has only the two endpoint values as its arrow data, with no nontrivial isotropy group at a given endpoint. The symbols $q,p,z$ are target coordinates, not the position, momentum and time of a specified mechanical system. Their homogeneous commutator nevertheless provides a useful boundary-algebra test: the $-3\hbar^2/(2y)$ term survives despite the absence of a modular anomaly in the residual model. Higher-order deformation of the homogeneous quantum symmetry is therefore not evidence of anomalous bulk gauge symmetry. The contact model separates a deformation of the observable bracket from the obstruction to invariance of the residual measure.

\section{Discussion and conclusions}

The two singular examples separate three questions which are often conflated: solvability of a bulk residual QME, cyclicity of an endpoint deformation algebra, and existence of a formal boundary observable reduction. For $\tau=\operatorname{tr}C\ne0$ in the first family, both have a nonzero modular class detected at the rank-zero stratum, a topology-dependent residual obstruction, a twisted trace with an outer automorphism, and a regular formal interval reduction in which the automorphism becomes inner. However, the nonzero Jacobi bivector produces a new effect even though the underlying Poisson tensor admits an affine normal form: the homogeneous Jacobi lifts no longer have the exact undeformed commutator of the first family. The higher-order terms are compatible with the Rees grading and endpoint maps. The contact example shows that neither singularity nor modular non-unimodularity is a necessary consequence of a nonzero Jacobi bivector. Its separate pair-groupoid reduction yields an exact observable algebra, while its homogeneous Moyal commutator also has a higher-order correction, independently of the modular class.

The general residual analysis of Section~\ref{sec:bulk} clarifies the origin and the domain of validity of the first of these obstructions. For any finite-dimensional Lie algebra $\mathfrak g$ and the absolute cohomology-ring connection complex, the divergence calculation gives
\begin{equation}
 \Delta S_K=\chi(\Sigma)\vartheta(c),\qquad
 \vartheta(X)=\operatorname{tr}(\operatorname{ad}_X).
\end{equation}
This factorization is a specialization of the general residual modular and unimodularity mechanisms studied in \cite{BMZ,BCM,BraunLazarev}. It does not determine by itself the cohomology class on every restricted dual target. Moreover, for fixed $A$ on a connected surface with nonempty boundary, the relative connection ring has no degree-zero component, and the divergence vanishes. Thus, even on a source with the same Euler characteristic, the absolute and relative residual complexes need not have the same quantum obstruction. The vanishing of the latter is not a statement about the modified QME with arbitrary boundary data.

For a closed source with $\chi(\Sigma)\ne0$, the calculation in Section~\ref{sec:genres-counterterms} identifies the exactness problem on the open domain $V\subset\mathfrak g^*$ with the Lie algebra cohomology of the infinitesimal coadjoint action. In particular, a solution of
\begin{equation}
 \mathcal V_X h=\vartheta(X),\qquad X\in\mathfrak g,
 \qquad \mathcal V_X(B)=-\operatorname{ad}_X^*B,
 \label{eq:disc-scalar-counterterm}
\end{equation}
is necessary and sufficient for a smooth residual counterterm. The corrected action $S_K+i\hbar\chi(\Sigma)h(B)$ solves the residual QME exactly. The criterion has a direct interpretation in Poisson geometry. Indeed, let $B_I$ be the linear coordinates dual to $T_I$, let $\Pi^{IJ}=f_{IJ}{}^K B_K$, and take the flat density $\rho_0$ in these coordinates. In the modular convention of equation \eqref{eq:change-density}, one has
\begin{align}
 X_{\rho_0}(B_J)&=\partial_{B_I}\Pi^{IJ}
 =-\vartheta(T_J),\notag\\
 \{h,B_J\}_\Pi&=f_{IJ}{}^K B_K\partial_{B_I}h
 =-\mathcal V_{T_J}h.
\end{align}
Consequently, equation \eqref{eq:disc-scalar-counterterm} is equivalent to $X_{\rho_0}=\{h,\cdot\}_\Pi$. From equation \eqref{eq:change-density}, the positive density $\rho_h=e^{-h}\rho_0$ then satisfies $X_{\rho_h}=0$. Conversely, any smooth strictly positive invariant density on $V$ has the form $e^{-h}\rho_0$ and gives a solution of equation \eqref{eq:disc-scalar-counterterm}. Hence, under the closed-source hypotheses of the restricted-target analysis in Section~\ref{sec:genres-counterterms}, the following conditions are equivalent:
\begin{align}
 [\Delta S_K]=0
 &\quad\Longleftrightarrow\quad [\vartheta]_V=0
 \text{ in }H^1(\mathfrak g,C^\infty(V))\notag\\
 &\quad\Longleftrightarrow\quad [X_{\rho_0}]=0
 \text{ in }H^1_\Pi(V),
 \label{eq:disc-modular-equivalence}
\end{align}
where $[\vartheta]_V$ is the class of the character with smooth function coefficients. This is the linear Poisson realization of the modular class which here it is used to relate the existence of a residual counterterm to the existence of a smooth positive invariant density on precisely the same target domain. The hypothesis $\chi(\Sigma)\ne0$ is essential for the first equivalence, since for a source with zero Euler characteristic the residual anomaly vanishes independently of the target modular class.

The stabilizer condition from equation \eqref{eq:genres-stabilizer} is a pointwise test for equation \eqref{eq:disc-scalar-counterterm}. For instance, on a coadjoint orbit the prescription $\lambda_B(\mathcal V_X)=\vartheta(X)$ defines a one-form on the orbit provided that $\vartheta$ vanishes on all its stabilizer Lie algebras. This form is closed along the orbit, since
\begin{equation}
 d_{\rm orb}\lambda(\mathcal V_X,\mathcal V_Y)
 =\mathcal V_X\vartheta(Y)-\mathcal V_Y\vartheta(X)
 -\lambda(\mathcal V_{[X,Y]})=-\vartheta([X,Y])=0.
\end{equation}
Here $d_{\rm orb}$ denotes the exterior differential on the orbit (or its connected open pieces in $V$). Equation \eqref{eq:disc-scalar-counterterm} requires $dh$ restricted to the orbit to coincide with $\lambda$. A global smooth solution thus requires the periods of $\lambda$ on closed curves in the orbit pieces to vanish, as well as the existence of a compatible smooth choice of primitives transverse to the orbits. At a rank-zero point the stabilizer is the whole Lie algebra and the condition reduces to $\vartheta=0$. On the regular components of the one-dimensional affine model and of the straightened nonzero-bivector model, $h=\log|x|$ and $h=\log|u|$, respectively, solve the scalar equation but do not extend smoothly across the rank-zero loci. The distinction between the two regimes is therefore intrinsic to the restricted Poisson target and is not determined solely by the modular character with trivial coefficients. No general global solvability claim follows from the pointwise stabilizer condition alone.

For a general trivialized Jacobi pair $(\pi,R)$, the poissonization is $\Pi=\partial_y\wedge R+y^{-1}\pi$. With a smooth positive base density $\mu$ (also denoting its coordinate density by $\mu$) and $\rho=y^\kappa dy\,\mu$, the components of the poissonization are $\Pi^{yi}=R^i$ and $\Pi^{ij}=y^{-1}\pi^{ij}$. Thus
\begin{align}
 \rho^{-1}\partial_I(\rho\Pi^{Iy})&=-\mu^{-1}\partial_i(\mu R^i),\notag\\
 \rho^{-1}\partial_I(\rho\Pi^{Ij})&=\kappa y^{-1}R^j+y^{-1}\mu^{-1}\partial_i(\mu\pi^{ij}),
\end{align}
which gives
\begin{equation}
 X_\rho=-(\operatorname{div}_\mu R)\partial_y+y^{-1}(\operatorname{div}_\mu\pi+\kappa R),\qquad
 (\operatorname{div}_\mu\pi)^j=\mu^{-1}\partial_i(\mu\pi^{ij}).
\end{equation}
This is a Poisson modular representative, not an identification with the intrinsic Jacobi modular class. At a simultaneous zero of $R,\pi$, nonvanishing of either component proves non-exactness because every Hamiltonian vector vanishes there. Away from such points, global exactness is a cohomological rather than merely algebraic condition. In general, local unimodularity on regular leaves does not guarantee a global invariant density. In particular a density of this homogeneous form is invariant exactly when $\operatorname{div}_\mu R=0$ and $\operatorname{div}_\mu\pi+\kappa R=0$. More general densities are governed by equation \eqref{eq:change-density} with $\rho$ in place of $\rho_0$. For a contact manifold of dimension $2n+1$ with contact form $\alpha$, the symplectic Liouville density on the symplectization is, up to a constant and orientation,
\begin{equation}
 \frac{|(d(y\alpha))^{n+1}|}{(n+1)!}
 =\frac{y^n}{n!}\,|dy\wedge\alpha\wedge(d\alpha)^n|.
\end{equation}
Its invariance follows from Hamiltonian preservation of the symplectic form and gives a different mechanism for cancellation. The residual BV obstruction is governed by the Poisson modular class in the finite-dimensional AKSZ setting under the hypotheses of \cite{BMZ,BCM}. The restriction argument leading to equation \eqref{eq:disc-modular-equivalence} relies specifically on the linear BF normal form and the transformation of its scalar dual zero-mode. A corresponding necessary and sufficient residual criterion for general nonlinear Jacobi targets would require a separate analysis of the residual differential, including possible higher operations, and cannot be inferred from the linear model.

A general homogeneous quantization should preserve $\mathcal L_Z\Pi=-\Pi$ by an appropriate graded deformation. The existence of a homogeneous star product globally, especially for a nontrivial Jacobi line bundle, requires control of the global construction and transition data. Exact representation of the classical Jacobi Lie algebra is a stronger condition than homogeneous associativity. The example in Section~\ref{sec:nonzero} demonstrates the distinction. For example, consider a Weyl-type star commutator $[F,G]_\star/(i\hbar)=\{F,G\}+\hbar^2 B_3(F,G)+O(\hbar^4)$ and a proposed even corrected lift $\widetilde J_f=J_f+\hbar^2 K_f+O(\hbar^4)$, with $ZK_f=-K_f$ to preserve total weight. The condition of an undeformed Jacobi Lie representation at order $\hbar^2$ becomes
\begin{equation}
 \{J_f,K_g\}-\{J_g,K_f\}-K_{\{f,g\}_J}=-B_3(J_f,J_g).
 \label{eq:lift-cohomology-condition}
\end{equation}
The left hand side is the Chevalley--Eilenberg coboundary for the representation $f\mapsto\{J_f,\cdot\}$ on functions of weight $-1$. The order-$\hbar^2$ Jacobi identity for the star commutator implies that the right hand side is a cocycle in this module. Whether its class is zero, for a specified admissible class of corrections (for example local differential maps in $f$), is a separate deformation-cohomology question. An equivalence transformation of star products must likewise be specified before claiming a general obstruction. One must not infer an obstruction for every ordering from a single star product.

For an integrable poissonization, the source-simply-connected symplectic groupoid is the natural classical interval reduction. Its existence and smoothness are genuine additional hypotheses in the nonlinear case. The present quantum BFV proof uses globally adapted cotangent coordinates, regular constraints, contractible internal fibers and a specific Weyl product. General groupoids need not have these properties. The local contractions are able to encounter global topology and quantization transition obstructions. Modular cocycles are natural candidates for quantum implementation on a groupoid, but multiplicativity of a classical function does not by itself establish innerness in a chosen global star algebra. Indeed, if $L=L_0+O(\hbar)$ is star-invertible with $L_0>0$ and $\sigma=1+i\hbar X_\rho+O(\hbar^2)$, comparison of the first-order terms in $L\star\mathcal Q_\pm(F)\star L^{-1}=\mathcal Q_\pm(\sigma F)$ requires
\begin{equation}
 \{\log L_0,\mathsf t^*F\}_\Gamma=\mathsf t^*(X_\rho F),\qquad
 \{\log L_0,\mathsf s^*F\}_\Gamma=\mathsf s^*(X_\rho F).
\end{equation}
These equations, followed by the higher-order intertwining equations, are necessary tests for a proposed implementer in the same orientation convention as equation \eqref{inner}. Establishing the required quantum endpoint maps and compatibility with multiplication is an independent problem.

Finally, none of these results constructs a renormalized continuum BV--BFV state on arbitrary two-dimensional cobordisms, a full modified QME with unfixed boundaries and corners, or its sewing. The formal interval comparison is not a proof of two-dimensional path-integral gluing. Nor does it give a positive Hilbert-space completion or a quantum equivalence of the direct JSM and its poissonization. These are the next research directions, together with a genuinely nonlinear singular Jacobi example whose poissonization has no global affine normal form. The general residual criterion and the explicit affine and contact interval reductions have different scopes. In particular, the vanishing or nonvanishing of the class in equation \eqref{eq:disc-modular-equivalence} alone does not determine the existence of a formal quantum BFV observable algebra for a general target. The present results isolate which mechanisms can already be demonstrated exactly and which require new mathematical input.

\section*{Acknowledgments}

The author thank to C. F. L. Godinho and M. C. Rodriguez for discussions. This work was partially supported by the Basic Research Grant (APQ1) from the Carlos Chagas Filho Foundation for Research Support of the State of Rio de Janeiro (FAPERJ), grant number E-26/210.511/2024.
During the preparation of this manuscript, ChatGPT 5.6 (OpenAI) was used as an auxiliary tool for improving the presentation of the text and for checking references and bibliographic information. All scientific analyses, results, interpretations, and conclusions are the sole responsibility of the author.

\end{document}